\documentclass{aa}
\usepackage{float} 
\usepackage{upgreek}
\usepackage{graphicx}
\usepackage{amsmath}
\usepackage{txfonts}
\usepackage{hyperref}
\usepackage[version=4]{mhchem}
\usepackage{lipsum}
\usepackage{natbib}
\usepackage{subcaption}         
\usepackage{lscape}             
\usepackage{placeins}           
                                
\begin{document}
   \title{Evolution of dust activity and coma properties of comet C/2017 K2 (PANSTARRS)}


%

   \author{I. Kulyk\inst{1}\fnmsep\thanks{Corresponding author: leda@mao.kiev.ua}
        \and A. Kasianchuk\inst{1,2}    
        \and M. Hus\'{a}rik\inst{3}
         \and Ch. Onken\inst{4}
         \and A. Baransky\inst{5}
         \and F. Kugel\inst{6}
         \and A. Diepvens\inst{7}
         \and S. Borysenko\inst{1}
        }

   \institute{Main Astronomical Observatory of National Academy of Sciences of Ukraine, 03143, Kyiv, Ukraine
   \and Taras Shevchenko National University of Kyiv, 04053, Kyiv, Ukraine
   \and Astronomical Institute of the Slovak Academy of Sciences, 05960 Tatransk\'{a} Lomnica, The Slovak Republic
   \and Research School of Astronomy and Astrophysics, Australian National University, Canberra, ACT 2611, Australia
   \and Astronomical Observatory,Taras Shevchenko National University of Kyiv, 04053, Kyiv, Ukraine 
   \and Observatoire Chante-Perdrix, F-04150, Dauban, France
   \and Olmen Observatory C23, B-2491 Olmen, Belgium}
   \date{Received September 30, 20XX}

 
  \abstract
{The dynamically new comet C/2017 K2 (PANSTARRS) is remarkable for its activity detected at exceptionally large heliocentric distances, extending to about 25~au. This provides a unique opportunity to investigate cometary activity and the properties of cometary dust across a wide range of heliocentric distances.}
{Our aim is to investigate the evolution of the dust coma, its global photometric and color properties, and the dust-emission regimes, based on observations obtained from 2017 to 2025 over heliocentric distances of $15.3$--$5.1$~au pre-perihelion and $5.3$--$8.5$~au post-perihelion.}
{We performed broadband photometry and modeled the coma morphology by simultaneously fitting the observed isophotes and jet-like features using a Monte Carlo approach. The activity level was characterized with the $Af\rho$ technique, while the wavelength dependence of the dust reflectivity was quantified using the normalized reflectivity gradient.}
{The $Af\rho$ evolution indicates a gradual increase in cometary activity from 16 to 10~au, followed by an apparent enhancement near 8--9~au. The normalized reflectivity gradient demonstrates steep reddening at shorter wavelengths and an approximately neutral slope in the red spectral region, with variations consistent with observational uncertainties. To reproduce the coma morphology, our Monte Carlo model incorporates distinct dust-emission regimes associated with active areas on the nucleus. The fraction of dust particles emitted from the active areas before and after perihelion is about 15\% and 50\%, respectively. At large heliocentric distances, the coma contains particles with sizes of 10--250~$\mu$m, governed by a shallow power-law size distribution with the index between 2.0 and 2.5. The terminal ejection velocities of these particles are low, ranging from a few to several tens of $\mathrm{m\,s^{-1}}$ at large heliocentric distances. In contrast, grains emitted from the active areas have systematically higher ejection velocities, reaching 50--60~$\mathrm{m\,s^{-1}}$ at a distance of approximately 5~au and exceeding 160~$\mathrm{m\,s^{-1}}$ at 2.6--2.8~au.}
{}


   \maketitle
   \ifdefined\nolinenumbers\nolinenumbers\fi

\section{Introduction}
Comets preserve some of the most primitive material in the Solar System and provide important constraints on physical and chemical properties of icy planetesimals formed in the outer region of the protoplanetary disk (see, e.g., a review by \cite{2015SSRvMandt}). Moreover, as the only cometary bodies that can be studied in details, solar system comets provide a benchmark for interpretation of comet-like activity observed in extrasolar planetary systems \citep{2024A&ALuk, 2025MNRASHanlon,2026SSRvVrig}. The distant activity of solar system comets is of particular interest because it is driven by the sublimation of highly volatile species and reveals properties of dust released before the onset the water-ice sublimation regime. 

Among long-period comets, the dynamically new comet C/2017 K2 (PANSTARRS) \citep{2022A&ADobzh} is exceptional because its activity was detected at an unprecedented heliocentric distance of about 25 au \citep{2017Meech,2018Hui}. Combined with relatively small orbital perihelion at about 1.8 au, this provided a unique opportunity to investigate cometary activity and evolution of the cometary coma under different sublimation regimes. Selected characteristics of comet C/2017 K2, hereafter referred to as K2, listed in Table~\ref{tab:orbit}\footnote{Orbital parameters are taken from the JPL Small-Body Database: \href{}{ssd.jpl.nasa.gov/tools/sbdb\_lookup.html\#/?sstr=2017\%20K2}}.

The extraordinary brightness evolution of K2 stimulated extensive observational campaigns spanning a wide range of heliocentric distances and wavelengths. Pre-perihelion  photometric observations conducted between 16 and 9 au revealed a nearly symmetric coma with a canonical logarithmic surface brightness gradient of -1, dominated by large slowly moving dust particles with sizes exceeding $100~\mu$m \citep{2017Jewitt,2019Jewitt,2019Zhang,2021Jewitt}. The inferred dust mass-loss rate ranged from 60~$\mathrm{kg\,s^{-1}}$ to 200~$\mathrm{kg\,s^{-1}}$, accompanied by a steady increase in brightness without evidence of major outbursts. At a heliocentric distance of about 8.3 au, weak jet-like morphological features were detected in the coma, indicating localized activity on the nucleus \citep{2020ATelManzini}. Subsequent observations detected CO emissions in sub-millimeter spectral range at 6.7 au, confirming that distant activity of the comet was driven by super-volatile ices \citep{2021ApJYang}. Water-ice absorption features in the near-infared spectra were identified at 6.5 au and interpreted as signatures of icy grains recently released from the nucleus \citep{2021Kareta}. 

\begin{table}
\caption{Selected orbital and physical characteristics of C/2017 K2 (PANSTARRS).}
{ 
\label{tab:orbit}
\begin{center}
\begin{tabular}[t]{ll}\hline   

$a$, au                         & -2921.754 \\
$e$                             & 1.001     \\  
$q$, au                         & 1.797     \\
$i$,\textsuperscript{$\circ$}    & 87.555    \\
Earliest detected activity, au& 24.7 \tablefootmark{a}     \\
Discovery distance, au        & 16.1  \tablefootmark{b}    \\
$R_n$, km                     & $<$4.2  \tablefootmark{c}     \\
Perihelion date               & 2022-Dec-19.728\\ 
Dominant distant volatile     & CO, CO$_2$ \tablefootmark{d}   \\
\hline
\end{tabular}
\tablefoot{
\tablefoottext{a}{\cite{2017Meech, 2018Hui}}
\tablefoottext{b}{\cite{2017CBETWainscoat}}
\tablefoottext{c}{\cite{2025Woodward}}
\tablefoottext{d}{\cite{2017Meech,2019Jewitt,2021ApJYang,2023A&ACambianica}}
}
\end{center}
}
\end{table}

Negative linear polarization in the coma of approximately \mbox{-2\% -- -3\%} was measured at heliocentric distances 7.1--6.8 au and at a phase angle of $\sim~8^{\circ}$ \citep{Zhang:2022,Kochergin:2023}. Combined with the observed red continuum slope, it indicates the presence of micron-sized dust grains composed of a mixture of Mg-rich silicates and amorphous carbon in the cometary coma \citep{2023Zubko}. 

The volatile content of the coma was extensively investigated as K2 approached  a heliocentric distance of about 3 au, particularly within the transition region (3.5 -- 2.5 au), where water-ice sublimation is expected to become the dominant mechanism of cometary activity \citep{2023Kwon,2023A&ACambianica,2025hmiddouch,2025Ejeta,Cochran:2025}. 
The first unambiguous detection of CN gas, together with a possible detection of C$_{2}$ emissions, in the optical spectrum was reported by \cite{Cochran:2025} when the comet was at 3.4 au from the Sun. Analysis of the forbidden oxygen emissions suggests that the transition from CO/CO$_{2}$ driven activity to the water sublimation regime occurred between approximately 3.2 and 2.1 au \citep{2023A&ACambianica,Cochran:2025, 2025hmiddouch}. At heliocentric distances where cometary activity was predominantly driven by water-ice sublimation, K2 was the target of extensive observations with the James Webb Space Telescope (JWST), the Atacama Large Millimeter/submillimeter Array (ALMA), and NASA's Infrared Telescope Facility, covering wavelengths from the mid-infrared to the submillimeter domain \citep{2025Ejeta,2025Woodward,2026Roth}. Mid-infrared spectroscopy with the MIRI Medium Resolution Spectrometer onboard JWST at $r_{h}$=2.35 au provided detailed constraints on the mineralogical composition and size distribution of the coma dust \citep{2025Woodward}. The analysis revealed evidence for slightly different particle size distributions in the sunward and antisunward coma, likely caused by dust fragmentation, and suggested that the dust of K2 is more silicate-rich than that of most solar system comets \citep{2025Woodward}.

Among the previous investigations, \citet{2025hmiddouch} provides the most extensive characterization of the comet's activity, based on systematic $Af\rho$ measurements covering the heliocentric distance range 15.18--1.94 au before perihelion and 1.87--8.46 au after perihelion. In this paper we complement these observations with new broadband photometric measurements that extend the temporal coverage of the comet's activity and investigate the evolution of $Af\rho$ and normalized reflectivity gradient. We use a Monte-Carlo approach to model the multi-epoch images of the cometary coma and constrain  some physical parameters of dusty grains and their evolution during the transition from supervolatile- to water-ice driven activity.

The paper is organized as follows. Section~2 describes the observations and data reduction procedures. Section~3 presents the methods of the photometric analysis and dust modeling. The results are presented and discussed in Section~4, and the main conclusions are summarized in Section~5.     

\section{Data overview, observing and processing techniques}
\subsection{Observations}
Observations of K2 were obtained between 2017 and 2025 using telescopes with apertures ranging from 0.4 to 2.0~m at several observing sites. The main instrumental parameters are summarized in Table~\ref{tab:Telescopes}.

At heliocentric distances between 15.3 and 13.0 au, imaging was performed with the 0.7-m (f/16) reflector of Kyiv comet station (MPC code: 585, Ukraine), equipped with a FLI PL47-10 CCD detector with 1027$\times$1056 pixels. The pixel scale was 0\farcs95 per pixel, corresponding to a field of view (FOV) of $16.3\arcmin\times16.7\arcmin$. Observations were obtained in the standard Johnson–Cousins R band.

At a heliocentric distance range of 12.4 - 5.1 au, observations were carried out with the 2-m Ritchey–Chrétien telescope (f/8) at Peak Terskol Observatory (MPC code: B18, North Caucasus, Kabardino-Balkaria). The FLI PL4301 CCD was mounted at the Cassegrain focus. The image scale of 2084$\times$2084 pixel array was 0\farcs62 per pixel in $2\times2$ binning mode, providing a FOV of $10.8\arcmin\times10.8\arcmin$. Broadband BVRI filters closely matching the Johnson–Cousins system were used.

In parallel, the observations  were conducted with the 1.3-m Nasmyth–Cassegrain telescope (f/8.4) at Skalnat\'{e} Pleso Observatory (MPC code: 056, Slovak Republic) covering heliocentric distances  $r_{\mathrm{h}} = 11.4$–7.8 au. The CCD detector with 1032$\times$1024 pixels provided a plate scale of 0\farcs57 per pixel and a FOV of $9.8\arcmin\times9.7\arcmin$. The broad-band Bessel filters B, V, and R were employed.

Unfiltered images of the comet were acquired with the 0.4-m (f/2.8) reflector at Chante-Perdrix Observatory (MPC code: A77, Douban, Banon, France). The ATIK-460EX camera with 2749$\times$2199 square pixels of 4.5 $\mu$m  was utilized resulting in a plate scale of 0\farcs83 per pixel and a FOV of $38\arcmin\times30\arcmin$. These data were used to investigate coma and tail morphology and estimate properties of cometary dust applying Monte-Carlo approach.

Observations obtained during three runs in June–July, 2022 were used to model the cometary coma near the water-ice sublimation zone ($r_{\mathrm{h}} \sim 3$ au). These data were acquired with the TEC 0.2-m (f/9) refractor at Olmen Observatory (MPC code: C23, Balen, Belgium), equipped with the SBIG ST-10XME CCD and a focal reducer. An array of 2184$\times$1472 pixels with a scale of 0\farcs84 per pixel supplies a FOV of $10.4\arcmin\times6.0\arcmin$. A luminance filter ($Lum$) was used, which transmits the visible range between 400 and 720 nm with an approximately constant response while blocking UV and IR radiation. This dataset similar to the unfiltered images described above served for the modeling properties of dust particles populated the cometary coma. 

Post-perihelion observations at $r_{\mathrm{h}} \approx 5$ au were obtained with the 1.35-m (f/4.8) telescope SkyMapper at Siding Spring Observatory (MPC code: Q55, Australia). The mosaic detector consists of 32 CCDs, each of them has 2048$\times$4096 pixels with a plate scale of 0\farcs50 per pixel and a FOV of $34\arcmin\times17\arcmin$. The filter set is broadly similar to the SDSS system, with some differences \citep{Bessel2011}.

The final dataset analyzed here was obtained on the post-perihelion leg of the comet's orbit at $r_{\mathrm{h}} \approx 8$ au with the upgraded 0.7-m (f/4) reflector at Kyiv comet station. The Moravian C4-16000EC CCD with 2696$\times$2696 pixels with 9.0 $\mu$m on a side provided a plate scale of 0\farcs62 per pixel and a FOV of $28\arcmin\times28\arcmin$.

Table in Table \ref{tab:ObsData} on page \pageref{appendix:tables} summarizes the observing circumstances: mid-exposure UT times, exposure durations, numbers of integrations per filter, mean airmass, seeing condition (in arcseconds and in kilometers as projected at the comet's distance). The corresponding geometric parameters, such as heliocentric and geocentric distances, phase angles, and true anomaly angles, are also listed in the table.

\begin{table*}
\small
\caption{Equipment of the observations.}
\label{tab:Telescopes}
{
\begin{center}
\begin{tabular}[t]{cccccccccc}
\hline
Telescope& Diameter&CCD&Pixel size& Scale &$\lambda$c/Filter& FWHM&Site\\
  & (m) && ($\mu$m$\times\mu$m) & (\textsuperscript{"}/pix)  & nm & nm& & \\
  \hline
RC&2.0&2084$\times$2084&24$\times$24&0.31(2$\times$2 bin)& 431 (B),547 (V) &100,90& Peak Terskol \\
--   &--    &   -- &   -- &  -- & 680(R), 797(I) & 111,110& --\\
SkyMapper&1.35&2048$\times$4096&15$\times$15&0.50&349(u),384(v)&42,28&SSO\\
 --  &  --  &   --   &     -- &   -- & 510(g),617(r)&156,156& -- \\
 -- &   --&     --&    -- &   --  & 779(i),916(z)&140,84& --\\
NC  & 1.3&1032$\times$1024&15$\times$15&0.28(2$\times$2 bin)& B,V,R& -- & Skalnat\'{e} Pleso\\
AZT-8&0.7&1027$\times$1056&16$\times$17&0.95& R&--&Kyiv Comet Station\\
AZT-8 (2025)&0.7&2696$\times$2696&9$\times$9&0.62& R&--&Kyiv Comet Station \\
T400&0.4&2749$\times$2199&4.54$\times$4.54& 0.83&Clear&  -- &Chante-Perdrix, Dauban\\
T200&0.2&2184$\times$1472&6.8$\times$6.8&0.84&Luminance& --& Balen\\
\hline
\end{tabular}
\end{center}
}
\end{table*}

\subsection{Image processing}
Standard image reduction procedures were used. Master bias, dark, and flat field frames were constructed as a median from the corresponding calibration images. All science images were reduced using these master frames, except for the SkyMapper data set, which was processed with the dedicated telescope pipeline \citep{Onken2024}. The level of sky background was estimated using the standard routine sky.pro from the IDL library \citep{stetson1987}.
During each observation night a series of comet images was obtained over a range of airmasses. However, this range was not always sufficient to derive reliably atmospheric extinction coefficients. Therefore, each individual image in the series was photometrically calibrated independently in order to determine the photometric zero-point (ZP) and color coefficient ($k_c$) according to the following equation:
\begin{equation}
\label{eq:phot_cal}
 m_{\ast,\lambda} = ZP_\lambda-2.5\log\left(\frac{F_\ast,\lambda}{t_{exp}}\right)+k_{c,\lambda}*CI_{\ast}
\end{equation}
Here, $m_{\ast,\lambda}$ denotes the magnitude of a standard star in the corresponding photometric band; $F_{\ast}$ is the stellar signal measured in ADU within a circular aperture with a radius of 3$\times$FWHM; $CI_{\ast}$ represents the corresponding stellar color index.   
The stability of the measured color coefficient within the series was used as an indicator of the stability of the atmospheric conditions during the observations. The images for which the derived color coefficient exhibited significant variations were excluded from the further analysis.  In order to reduce data obtained with the standard Johnson-Cousins filters the photometric catalog Gaia EDR3 Part6 (I/360 syntphot) was utilized \citep{Riello_2021, Montegriffo_2023}. The synthetic B,V,R,I magnitudes of the corresponding background stars from the catalogue were used to solve Eq. \eqref{eq:phot_cal}. For the images obtained with the SkyMapper telescope, the SkyMapper Southern Survey (SMSS) DR4 served as the reference photometric catalogue \citep{Onken2024}. 
To achieve a higher signal-to-noise ratio, the selected images were shifted to align the comet photocenter and then median-combined into a single image. Additionally, the same procedure was applied to align the stellar centroids and produce a combined image with the background stars. The selected stars on each stacked image were measured again and Eq. \eqref{eq:phot_cal} were solved once more to determine the zero point and color term required for calibration of the comet flux. The root-mean-square errors estimated from regression was approximately the same for different filters, varying between 0.02 and 0.05 mag.  

The set of increasing apertures was used to measure the comet flux.
The residual background signal was estimated from an annular aperture covering the area outside of the cometary coma. Photometric uncertainty on each object, $\sigma$, was computed as $\sigma=(\sigma^{2}_{stat}+\sigma^{2}_{k})^{1/2}$, where $\sigma_{stat}$ and $\sigma_{k}$ are respectively the statistical error, dominated by background uncertainty, and the error of the photometric coefficients deduced from the regression of the selected standard stars. To evaluate $\sigma_{stat}$ the S/N equation was taken from \cite{merlin1995}.

\section{Methods}

\subsection{Photometry}
To quantify the comet activity the $Af\rho$ parameter was calculated \citep{ahearn1984}. It corresponds to the product of the bond albedo $A$, the filling factor $f$ within the aperture field of view (the number of particles times their mean cross-section and divided by the area of the field of view), and the linear radius of the aperture, $\rho$, projected
on the sky-plane at the object distance:

\begin{equation}\label{eq:dst}
Af\rho=\frac{4\Delta^{2}r^{2}10^{0.4(m_{sun}-m)}}{\rho}.
\end{equation}

Here, $\Delta$  and $r$ are the geocentric and heliocentric distances, expressed in cm and au, respectively; $m_{sun}$ is the solar magnitude in the filter used; $m$ is the object apparent magnitude measured within the given aperture. To correct apparent magnitudes to a phase angle of 0\textsuperscript{$\circ$}, a linear phase function with a coefficient of 0.02 -- 0.04~\(\mathrm{mag}\,\mathrm{degree}^{-1}\) is commonly adopted for most Solar System comets, as well as for the interstellar comet 2I/Borisov \citep{meech1987, 2019Jewitt}. Recently an opposition surge superimposed on the linear phase function was reported for the interstellar comet 3I/ATLAS within a narrow phase angle interval of 1-3\textsuperscript{$\circ$}. Outside this interval, the phase function remains well described by a linear coefficient of 0.02--0.04~\(\mathrm{mag}\,\mathrm{degree}^{-1}\) \citep{2026arXiv260618751M}. Since our observations of K2 were obtained at phase angles between 3.7\textsuperscript{$\circ$} and 10.9\textsuperscript{$\circ$} and little is known about the opposition surge for the Solar System comets, we adopted a linear phase function with a linear phase coefficient of 0.04~\(\mathrm{mag}\,\mathrm{degree}^{-1}\) to reduce the apparent magnitudes to 0\textsuperscript{$\circ$} \citep{meech1987}. The derivative of Eq.\ref{eq:dst} was taken to obtain an error estimation on the $Af\rho$ parameter.

The $Af\rho$ can be used to estimate the dust production in assumption 
of a steady-state dust outflow model implying the symmetric grain ejection, constant nucleus dust production rate, and the constant velocity of ejected particles. 
In this case the volume density of emitted grains is in inverse proportion to the squared distance from a nucleus, $N_d\sim\rho^{-2}$, then the radial surface brightness of continuum is expected to decrease as $\rho^{-1}$. Under this condition the $Af\rho$ value should be aperture independent, however, it is good known that the surface brightness variation deviates from reciprocal of the projected distance in the plane of the sky,  and $Af\rho$, therefore, varies with cometocentric distance \citep{jewitt1987}. 

To estimate reddening of sunlight scattered by coma grains the normalized reflectivity
gradient was calculated following expression from \citet{1986JM}:

\begin{equation} \label{eq:color}
S^\prime(\lambda_1,\lambda_2)=\frac{20}{\Delta\lambda}\frac{10^{0.4(CI_{\mathrm {com}}-CI_{\mathrm {sun}})}-1}{10^{0.4(CI_{\mathrm{com}}-CI_{\mathrm{sun}})}+1},
\end{equation}

\noindent where $S^{\prime}$ [\%/1000 \AA] is the normalized reflectivity gradient, $\Delta\lambda$ is the difference of effective wavelengths of the corresponding filter pairs measured in microns, $CI$ is the target and the solar color indices
measured in magnitudes \citep{2018Willmer}. The derivative of the equation was used to estimate uncertainty of $S^{\prime}$.

\subsection{Dust modeling}
In recent years, Monte Carlo modeling of cometary dust atmospheres has been widely used to analyze observations and retrieve physical properties of dust particles, e.g. \citet{Moreno:2025}, \citet{Ivanova:2025}, \citet{Korsun:2016}.

To fit the coma and tail of K2 we used a Monte-Carlo model that was described in details by \citet{2003Korsun, Korsun:2010}. Since we partially modified the model, the main points and changes introduced are outlined below.

The model is based on Monte Carlo formalism, where random $R_i$ number is generated for each dust particle $i$. The random number is uniformly distributed in the interval $0 \le R_i < 1$. The brightness distribution in cometary coma is built by tracing the trajectories of multiple test particles ejected from the nucleus in the preceding moments:  

\begin{equation}
\label{eq:1}
 T_i = R_i T_F. 
\end{equation}
Here, $T_F$ is the time interval from the some initial moment to the moment of an observation.

The outflow directions of dust particles are determined by the morphology of active areas on the nucleus surface. In the case of isotropic dust outflow the particle outflow direction has uniform probability and described by polar angles $\phi_{i}$ and $\theta_{i}^{(iso)}$:
\begin{equation}
\label{eq:2}
 \phi_i = 2\pi R_i, {} \cos{\theta_{i}^{(iso)}}=2R_{i}-1, 
\end{equation}

To model anisotropic conical emission, approximating both dust release from an illuminated surface region and localized emission from an active source on the nucleus, the isotropically generated polar angle was scaled by the cone half-opening angle $\epsilon$ thereby confining the particle trajectories to a cone around the emission axis:
\begin{equation}
\label{eq:3}
 \theta_{i}=\frac{\epsilon}{180^{\circ}}\theta_{i}^{(iso)}
\end{equation}
As the cone half-opening angle increases, the prescribed emission pattern gradually changes from a strongly collimated outflow to a broad hemispherically confined distribution. In the limiting case of $\epsilon=90^{\circ}$, the model provides an approximate representation of dust emission from the illuminated hemisphere.

Recent space missions to comet 67P/Churyumov-Gerasimenko have clearly shown that the irregular nucleus shape can cause the emission cone to deviate from the local surface normal \citep{Lin2015}. To account for this effect, we introduced an additional tilt angle of the emission cone to retrieve the observed inner coma morphology.

For the particle size distribution we assumed the frequently used power law with the power index $n$ \citep{2004Fulle,fink2009}:

\begin{equation}
a_{i}=\left(a_{\min }^{n+1}+\left(a_{\max }^{n+1}-a_{\min}^{n+1}\right) R_{i}\right)^{\frac{1}{n+1}},
\end{equation}
where $a_{i}$ is the radius of the particle, which leaves the gas drag zone, $a_{\min }$ and $a_{\max }$ are the sizes of the smallest and largest particles involved in the simulation, expressed in $\upmu$m.

We used the empirical formula of \citet{Sekanina:1992} for the initial terminal velocity of dust particles:
\begin{equation}
v_{d}(a) = \frac{r^{-0.5}}{A_0+B_0\sqrt{a}},
\label{eq:5}
\end{equation}

where $A_0$ and $B_0$ are the model parameters, $r^{-0.5}$ sets the heliocentric dependence of the ejection velocity, which corresponds to the canonical model of cometary dust acceleration driven by gas drag (e.g.,~\cite{Delsemme1982}. 

Additionally, we took into account random deviations in initial velocity using a normal distribution with a mean value of $v_{d}(a)$. The final initial velocity of the $i$-th particle was equal to:
\begin{equation}
V_{d}(a) = v_{d}(a)+\sigma Z_i,
\label{eq:6}
\end{equation}
here $\sigma = \frac{FWHM}{2.35}$ and $Z_i$ is a random variable following a standard normal distribution $N(0,1)$. Subsequently, we assumed FWHM = 0.1 m~$\mathrm{s}^{-1}$, but, in general, this should be considered as a model parameter.

The trajectories of  test particles are calculated in a non-inertial cometocentric reference system using the equations derived by \cite{Chorny:2005}:
\begin{equation}
    \begin{array}{l}
\ddot{\xi}=\mu_{s}(1-\beta) \frac{r+\xi}{y^{3}}+\mu_{c} \frac{\xi}{x^{3}}-\ddot{\theta} \eta-\dot{\theta}^{2} \xi-2 \dot{\theta} \dot{\eta}-\mu_{s} \frac{1}{r^{2}} \\
\ddot{\eta}=-\mu_{s}(1-\beta) \frac{\eta}{y^{3}}-\mu_{c} \frac{\eta}{x^{3}}-\ddot{\theta} \xi+\dot{\theta}^{2} \eta-2 \dot{\theta} \dot{\xi} \\
\ddot{\zeta}=-\mu_{s}(1-\beta) \frac{\zeta}{y^{3}}-\mu_{c} \frac{\zeta}{x^{3}}.
\end{array}
\end{equation}
Here, $\mu_s = Gm_s$ is the Sun's gravitational parameter, $\mu_c = Gm_c$ is the comet's gravitational parameter, and $r, \dot{\theta}, \ddot{\theta}$ are the comet's heliocentric distance, angular velocity, and angular acceleration relative to the Sun.
Therefore, $x=\sqrt[]{\xi^{2}+\eta^{2}+\zeta^{2}}$, $y=\sqrt[]{(r + \xi)^{2}+\eta^{2}+\zeta^{2}}$
is the relationship between heliocentric coordinates and cometocentric coordinates.
The $\xi$-axis is directed along the Sun-comet radius vector, the $\eta$-axis is directed opposite to the comet's velocity vector, and the $\zeta$-axis is normal to the orbital plane.

For the model with an active areas on the rotating nucleus, the additional geometric parameters were prescribed to constrain the nucleus spin axis and the source locations.
Two angles can specify the nucleus rotation axis in a cometocentric coordinate system: $I$ -- the obliquity of the axis to the comet's orbital plane and $\alpha' = \alpha + \nu$ -- the instantaneous angle measured between the direction toward the Sun at perihelion and projection of the nucleus axis on the orbital plane, $\nu$ denotes the true anomaly at the time of the observation. The nucleus rotation period is treated as a fixed model parameter. The location of the active area on the nucleus surface is defined by its latitude, $\varphi$, measured relative to the nucleus equator, and its initial longitude, $\lambda$, measured along the equator relative to the direction toward the Sun at perihelion that is a model parameter.

The trajectory of each individual particle outside of the collision zone -- defined as a sphere with a radius of $20\,R_N$ around the nucleus, where the nucleus radius is assumed to be $R_N = 4\text{ km}$ \citep{2025Woodward} -- is controlled by the $\beta$ parameter. For spherical particles, the canonical expression is:
\begin{equation}
    \beta=\frac{F_{R}}{F_{G}}=\frac{0.57 Q_{p r}}{\rho a},
\end{equation}
where $a$ and $\rho$ are the radius and bulk density of particle, expressed in $\upmu$m and g c$\mathrm{m}^{-3}$, respectively, and $Q_{pr}$ is the efficiency factor for radiation pressure. The approximation $Q_{pr}\approx1$ is often accepted, but this is not always the case (specifically for micron-size particles). In this work, we used the calculated coefficients $Q_{pr}$ depending on the radius and refractive index, m, of a spherical particle.

To describe the optical properties of spherical particles, we used a good known Bohren-Huffman-Mie scattering algorithm (BHMIE\footnote{\href{https://scatterlib.wdfiles.com/local--files/codes/bhmie.py}{A python implementation of the BHMIE algorithm is available here: https://scatterlib.wdfiles.com/local--files/codes/bhmie.py}}) \citep{bohren:2008}{}. For sphere with the radius $a$ and refractive index $m$ the scattering coefficients $Q_{sca}(m,a)$, $Q_{pr}(m,a)$, and the phase scattering function $P(m,\theta,a)$ were calculated and integrated over wavelengths, taking into account the convolution of the solar spectrum and the filter transmission curve. Following \cite{Kochergin:2023} (see Fig.4 in their paper) the  refractive index $m=1.5+0.02i$ was adopted, which was originally derived from a model fit to the linear polarization measured within the phase angle interval $7.4^{\circ}$ -- $8.4^{\circ}$.

To account for the variation of dust production along the comet's orbit, we adopt a relative scaling weight $W(r)$, which reflects the dependence of the dust production rate $Q_d$ on heliocentric distance. The simplified relation between the dust production rate and the $Af\rho$ parameter was proposed by \cite{Weaver1997}, from which:
\begin{equation}
    Q_d(r) = \frac{(0.67)\cdot a\cdot \rho \cdot v(r) \cdot Af\rho(r)}{A}   \propto r^{-(\gamma + 0.5)}
\end{equation}
where $a$ is the average radius of particles, $\rho$ is the average density, $A$ is a particle geometric albedo, $v$ is the outflow dust velocity with a heliocentric index of -0.5, $\gamma$ characterizes the power-law slope of the $Af\rho(r)$ profile.  The $\gamma$ was calculated for individual segments of heliocentric distance $[r_{h1},r_{h2}]_{i}$ using a combined dataset containing the measurements presented in this work and taken from \cite{2025hmiddouch}. Consequently, within the distinct heliocentric distance ranges, the dust production activity is approximated by piecewise power-law functions:
\begin{equation}
    W_i(r) = C_i \, r^{-k_{i}}
\label{eq:wi}
\end{equation}
where $k_{i} = \gamma_{i} + 0.5$, and $C_i$ is the scaling constant for the $i$-th segment. 
The curve of $W(r)$ is shown in Fig.~\ref{figVelocity}. 
To prevent unphysical discontinuities at the boundaries of the adjacent segments, a linear interpolation scheme is applied.

On the pre-perihelion branch, the profile accounts for two major transitions between three distinct intervals requiring different power-law indices. On the post-perihelion branch, the model smoothly connects the near-perihelion activity to the distant outbound activity.
Specifically, the relative scaling weight is normalized to unity ($W = 1$) at $r = 1.87$~au, corresponding to the peak of dust activity where $Af\rho$ reaches its maximum value of $14\,127$~cm \citep{2025hmiddouch}.

To obtain the intensity of a pixel in the model image, we used a modified formula proposed by \citet{Bonev:2002} :

\begin{equation}
\begin{split}
    B(x,y) = \text{Const} \cdot W(x,y,r) \int_{a_{\min }}^{a_{\max }} & Q_{\mathrm{sca}}(m,a) P(m,\theta, a) \times \\
    & \times N(x, y, a) \pi a^{-n+2} \, \mathrm{d}a,
\end{split}
\end{equation}
where $N(x, y, a)$ is the number of particles with radius $a$ in the ($x, y$) pixel, and $\theta$ is the scattering angle of the observations. 
The modeled image was first convolved with a Gaussian point-spread function whose FWHM was set equal to the seeing during the observations. The convolved model image was then aligned with the observed image by matching their photocenters. The multiplicative constant was determined by matching the peak intensity of the aligned images. Finally, to reproduce the observational noise, the normalized model image was placed onto the observed image field before the isophotes were compared.

By adjusting the model parameters we aimed to reproduce not only the outer coma but also faint anisotropic features which were observed in the K2 coma \citep{2020ATelManzini}. In order to gain sufficient statistics, $2\times10^{8}$ ejected particles were generated along the considered arc of the orbit. The Larson-Sekanina filter \citep{Larson:1984} was applied on both the modeled and observed images in order to separate and compare the jet-like features occurring in the inner coma.  

When modeling the K2 dust environment, we omitted the dust particle sublimation, described by \citet{Korsun:2010}, in order to limit the number of free parameters in the model. 

\section{Results and discussion}
\subsection{Photometry}
\begin{figure}[ht!]
\centering
\includegraphics[width=\hsize]{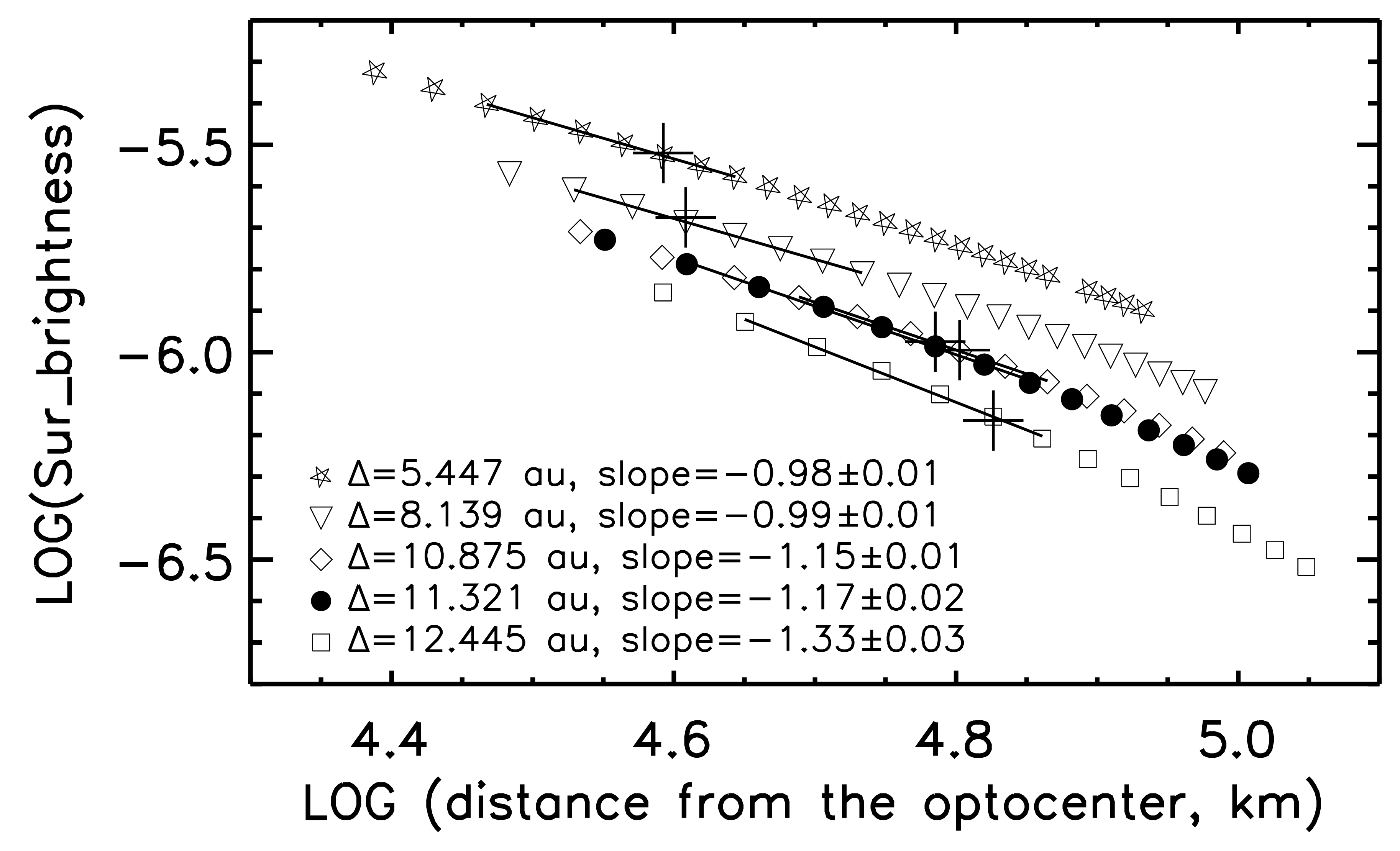}
  \caption{Surface brightness profiles of comet C/2017 K2 as a function of projected distance from the comet photocenter. The projected radii corresponding to the reference apertures used for the $Af\rho$ measurements are marked with crosses.}
     \label{surf_brt_ap}
\end{figure}

The measured apparent magnitudes, the $Af\rho$ values, reduced to a phase angle of 0\textsuperscript{$\circ$}, and the normalized reflectivity gradients are listed in Table \ref{PhotData1}, \ref{PhotData2}. Since the observations had been conducted at a range of heliocentric distances, the choice of a reference aperture to compare the $Af\rho$ values required careful consideration. In particular, the region around the comet's photocenter is affected by convolution with the point spread function, whereas the outer coma region is increasingly contaminated by background noise. Therefore, instead of adopting a fixed aperture size, we examined an azimuthally averaged surface brightness profile for each epoch and selected a reference aperture within the regions where a) the coma appeared nearly circularly symmetric, and b) the log-log surface brightness profile exhibited a slope of about -1.  Fig.~\ref{surf_brt_ap} shows examples of the surface brightness profiles and reference apertures selected for the different epochs. The apertures encompass coma regions at projected nucleocentric distances of approximately 39\,000--120\,000~km, depending on the observation epoch.

\begin{figure}[ht!]
\centering
\includegraphics[width=\hsize]{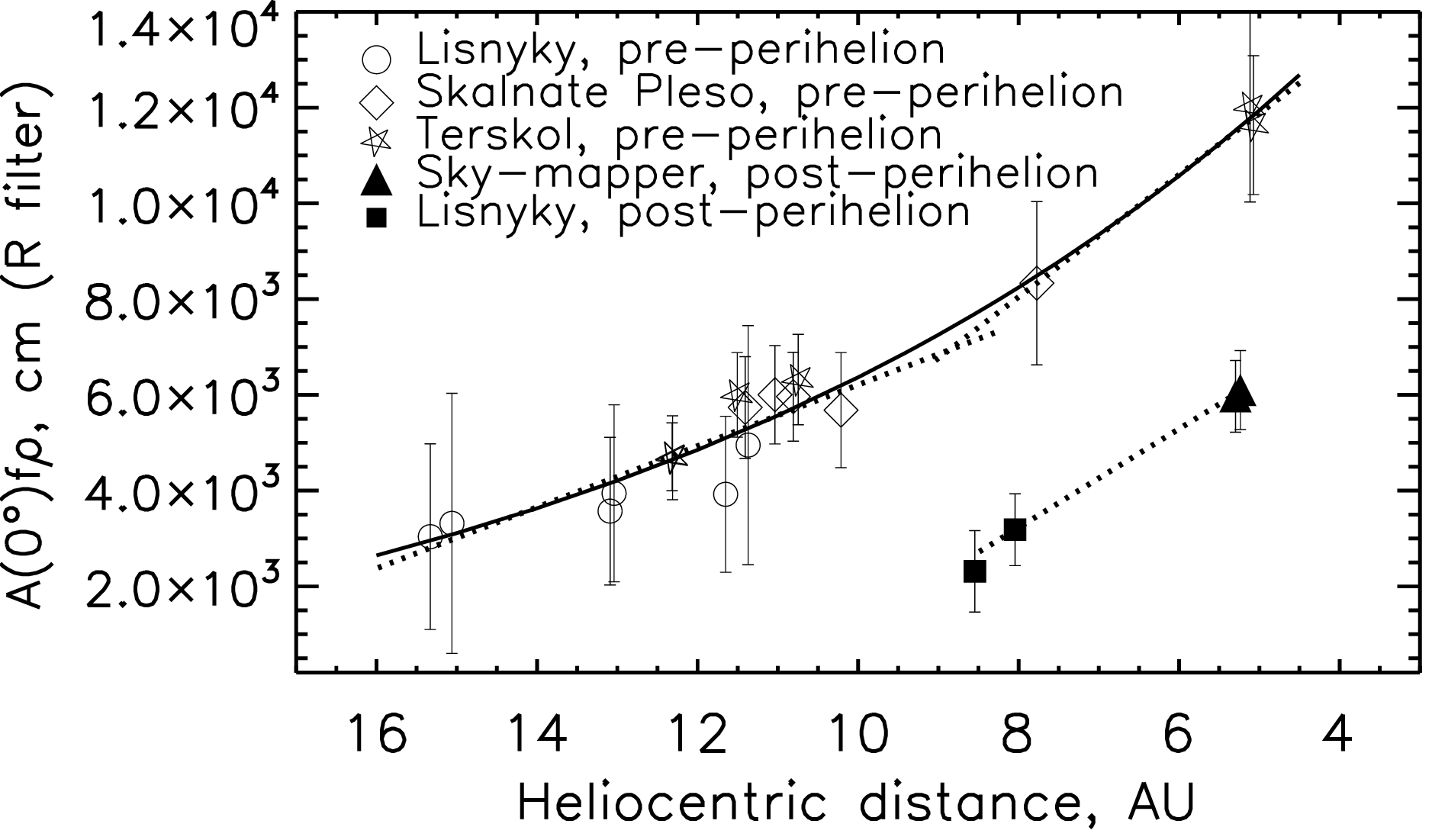}
  \caption{Dependence of the $A(0^\circ)f\rho$ on heliocentric distance. Open and filled symbols represent pre-perihelion and post-perihelion observations, respectively.}
     \label{afro_final}
\end{figure}

The $A(0^\circ)f\rho$ profile as a function of heliocentric distance shown in Fig.\ref{afro_final} indicates high cometary pre-perihelion activity, reaching up to 12\,000~ cm, which drops to nearly half that value after perihelion passage at comparable heliocentric distances. The heliocentric evolution of the K2's dust activity has been investigated over a wide range of heliocentric distances \citep{2017Meech,2019Jewitt_1,2024Milewski,2024Kwon}. The most detailed dataset of the measured $Af\rho$ values was published by \citet{2025hmiddouch}. The R-$A(0^\circ)f\rho$ values reported in this paper are in good agreement with the results  presented by \citet{2025hmiddouch} given the differences in the reference apertures and the phase function applied to reduce the data to $0^\circ$ phase angle. 

The extensive coverage of the heliocentric variation of the $Af\rho$s provided by \citet{2025hmiddouch} allowed the authors to distinguish several intervals corresponding to different stages of cometary activity. In particular, they reported a steady increase in $Af\rho$ between 15 and 13~au, while at heliocentric distances smaller than 12~au the comet exhibited a decrease in brightness, suggesting a decline in CO-driven activity. We did not find such a trend in the $Af\rho$ behavior; instead, the $Af\rho$ values increased gradually between 16 and 10~au. Our results suggest that a change in the $Af\rho$ profile likely occurred within the heliocentric distance range of 8--9~au. Although only three datasets were obtained at distances smaller than 8 au, we consider them reliable because the observations were carried out under favorable atmospheric conditions. A small change in the $Af\rho$ profile at these distances coincides with the first results published by \cite{2020ATelManzini}, regarding the detection of jets in the comet's coma and the possible onset of localized activity.

\begin{figure}[ht!]
\centering
\includegraphics[width=\hsize]{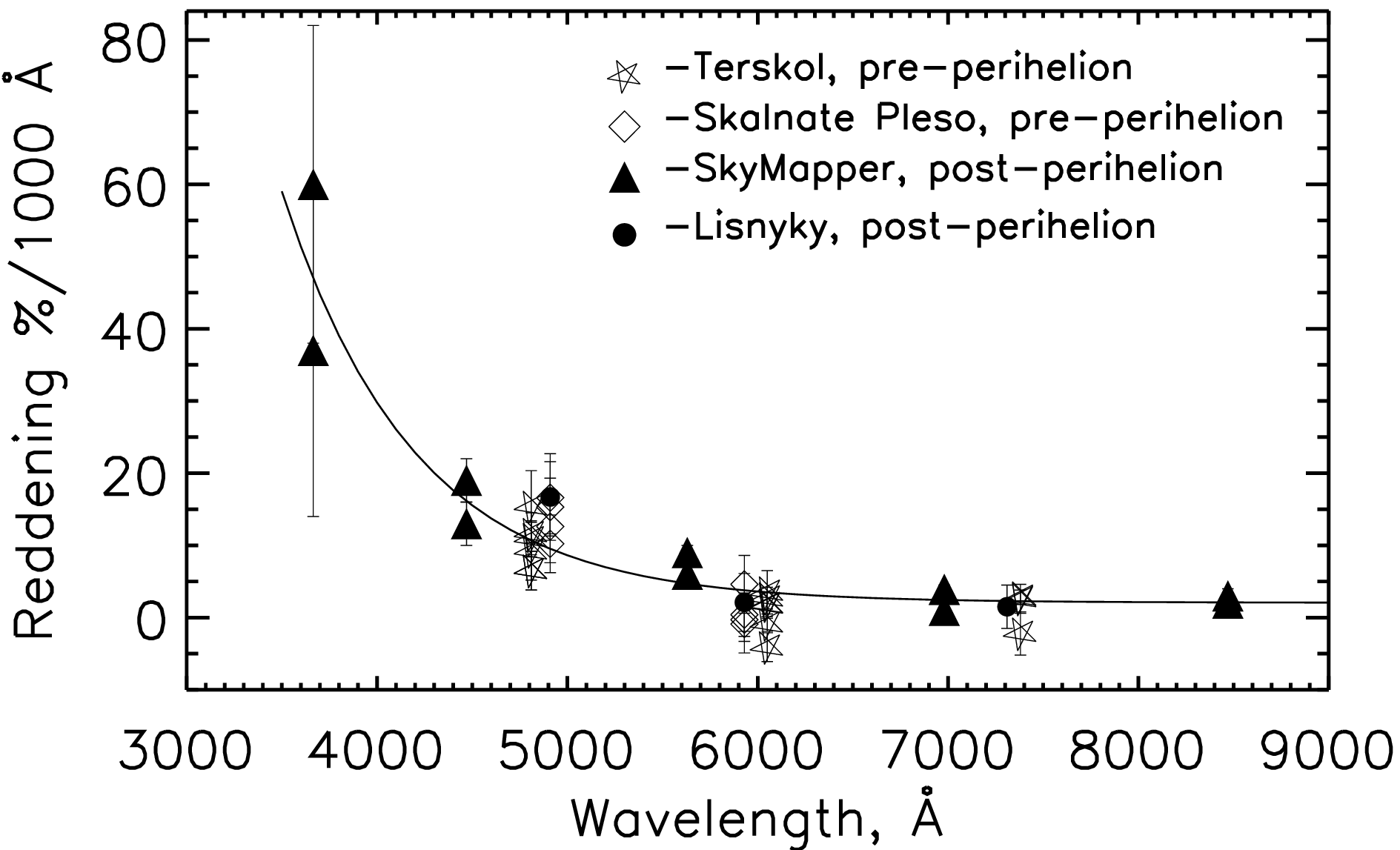}
  \caption{Spectral behavior of the normalized reflectivity gradient (reddening) for comet C/2017 K2. Data points corresponding to the middle of the spectral band used ($B-V$, $V-R$, etc.) represent observations obtained at different heliocentric distances.
  }
     \label{reddening_final}
\end{figure}

The magnitudes measured in pairs of adjacent filters were converted into normalized reflectivity gradients using Eq.~(\ref{eq:color}) and are listed in  Table \ref{PhotData3}. The calculated $S^{\prime}$ values consistently demonstrate the reddening of reflected sunlight, a phenomenon common to the majority of observed comets \citep{1992Storrs, 2018NIC, 2019Jewitt, 2024Holt}. The uncertainty in $S^{\prime}$ was estimated using standard error propagation and was determined largely by the uncertainties in the magnitudes measured in the two filters used. With the exception of the data obtained with the SkyMapper $u$ and $v$ filters, for which the comet was too faint, the mean uncertainty associated with the measurements does not exceed 4\%. The root-mean-square error of the average $S^{\prime}$ from the data, obtained at the different heliocentric distances (see Table~A.3), is comparable to the mean measurement uncertainty. Taking into account error values, the observed scatter in $S^{\prime}$ can be fully explained by the measurement uncertainties rather than temporal variations in the scattering properties of cometary dust, at least, at level of 4\% error. \citet{2021Kareta} reported a red reflectance spectrum for the K2 coma at a heliocentric distance of about 6.5 au before perihelion. The pre-perihelion reflectance slope measured by \citet{Zhang:2022} between the HST F475W and F775W filters (a wider interval than the $B-V$ band used in this work) was about 4.5\% per 100 nm within a nucleocentric distance of $\sim$ 10\,000 km,  and 7\% per 100 nm within $\sim$ 50\,000 km. At the same time, a negative polarization of approximately \(-2\text{\%}\) was found, which increased  to \(-3.5\text{\%}\) for the same nucleocentric distances. To explain the reddening of the reflectance spectrum and the negative polarization, the presence of micrometer-sized grains composed of optically red materials with aggregate structures was suggested for the K2 coma \citep{Zhang:2022,Kochergin:2023}. Fig.~\ref{reddening_final} illustrates the wavelength dependence of the reddening plotted versus the center of the spectral band used for the $S'$ calculations. The $S'$ values obtained at different heliocentric distances agree within the measurement errors and reveal a sharp increase in reddening toward the blue spectral region. 

\begin{figure}[ht!]
\centering
\includegraphics[width=\hsize]{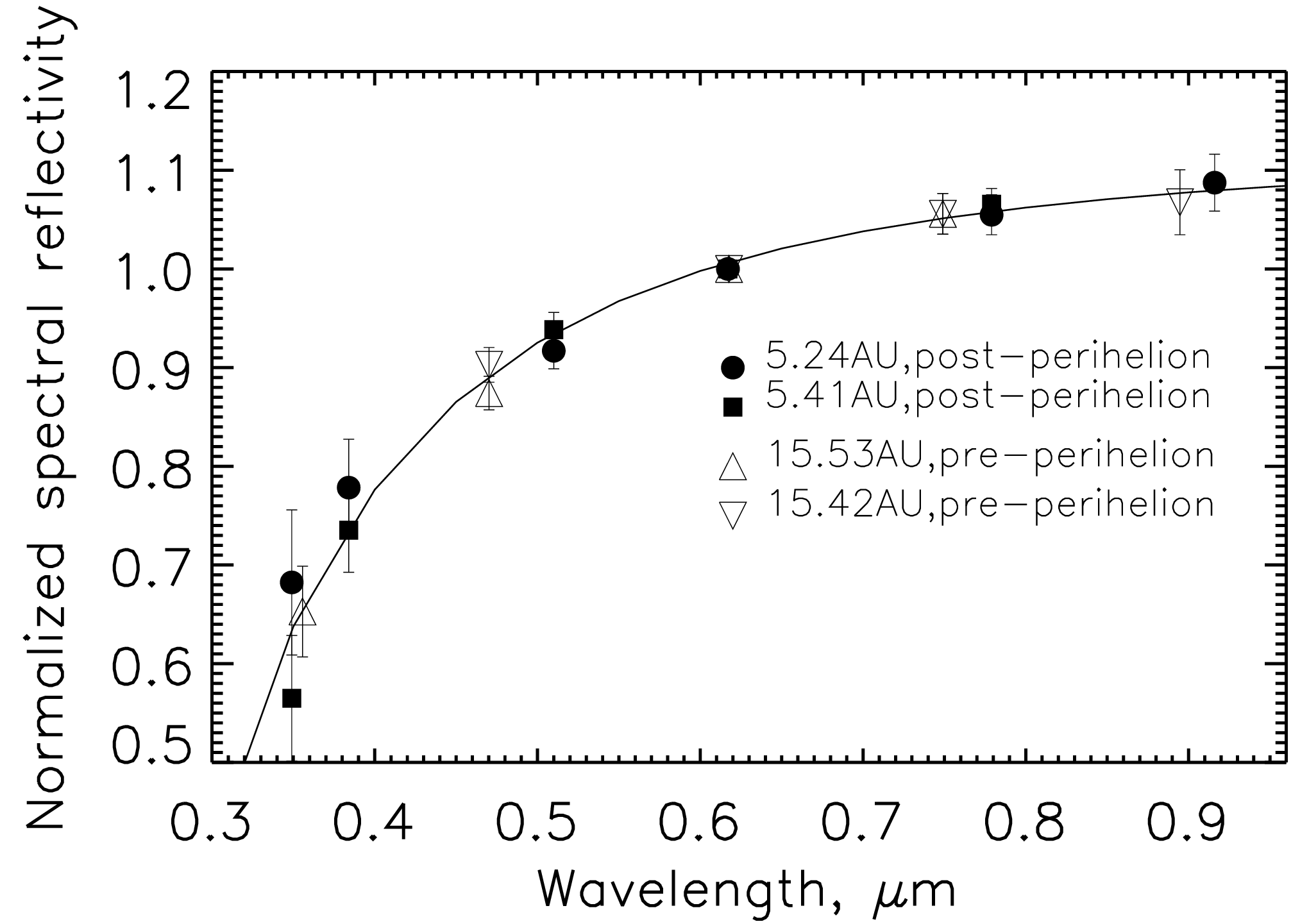}
  \caption{Spectral reflectivity of comet C/2017 K2 normalized to $\lambda$ = 0.65~$\mu$m obtained from the pre-perihelion observations at $\sim$ 15~au \citep{2017Meech} and post-perihelion at $\sim$ 5 au.
  }
     \label{reflectivity_final}
\end{figure}

The relative spectral reflectivity measured from pre-perihelion observations at heliocentric distances between 15.562 and 15.479~au was reported by \citep{2017Meech}. Given the similarity between the filter passbands used in that study and the SkyMapper photometric system, a direct comparison of pre- and post-perihelion reflectivity gradients is possible. For this purpose we converted the color indices to  spectral reflectivity and normalized them to the reference bandpass $\lambda$ = 0.65~$\mu$m \cite[see Eqs.~1 and 2 in][]{2017Meech}. Fig.~\ref{reflectivity_final} demonstrates good agreement between spectral curvature measured before and after perihelion passage. It would suggest that the global optical properties of the dust remained remarkably stable despite the evolution of the comet's activity. The larger spectral gradient measured at shorter wavelengths may indicate wavelength-dependent absorption by Fe-bearing and/or organic refractory components of the dust.   

\subsection{Dust properties}
To investigate the evolution of the K2's dust environment, the Monte Carlo model described above was applied on the pre- and post-perihelion images obtained at seven distinct observation epochs. The model parameters were constrained by reproducing the observed coma morphology and surface brightness distribution. We tried to minimize the number of free parameters in order to reduce the degeneracy of the solutions, introducing additional parameters only when simpler parameterizations failed to reproduce the observations satisfactorily. The parameter values were adjusted iteratively through a trial-and-error exploration of the parameter space. Our goal was not to obtain a formally optimal fit for each individual epoch, but rather to identify the physically plausible model in which the temporal evolution of the model parameters remain consistent with the observed evolution of the coma. Table \ref{tab:combined_models} contains the best fit parameter set for each individual observation date that we refer below as observation epoch. To reproduce the morphology of both the inner and the outer part of the observed coma, the model incorporates one or two active areas characterized by different cone half-opening angles ($\epsilon$). Three different ejection regimes are considered:

\begin{itemize}
    \renewcommand{\labelitemi}{--}
    \item regime~1 describes a broad conical emission directed toward the Sun. For sufficiently large cone angles, the model approximates dust emission from the illuminated hemisphere. During modeling, it became necessary to introduce a linear variation of $\epsilon$ over the time interval $T_F$, from an initial value to the value corresponding to the observation epoch;
    \item regime~2 is confined to a localized active region at nucleus latitude $\varphi$ while the orientation of the nucleus spin axis is defined by $\alpha$ and $I$;
    \item regime~3 accounts for an additional active area from the nightside hemisphere along the antisolar direction. To reproduce the coma morphology from both the 2022 and 2024 observation epochs, the first and third regimes should be incorporated in the model simultaneously.
\end{itemize}
Furthermore, the central axis of the ejection cone in each regime may be slightly tilted relative to the local surface normal.

\subsubsection{\textit{The 2021 March 20 and June 9 observation epochs}}
\begin{figure}[t!]
\centering
\includegraphics[width=\hsize]{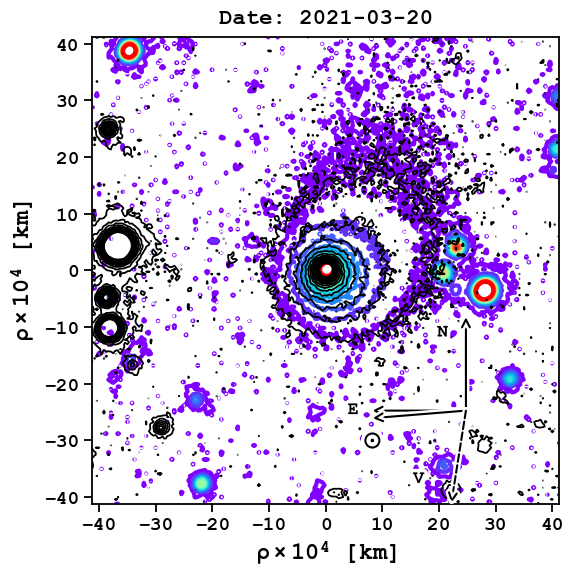}
  \caption{Isophotes of the observed (colored) and modeled (black) images of comet C/2017 K2 (PANSTARRS) obtained on March 20, 2021 at a heliocentric distance of 6.8 au.}
     \label{fig2021-03-20}
\end{figure}

\begin{figure}[t!]
\centering
\includegraphics[width=\hsize]{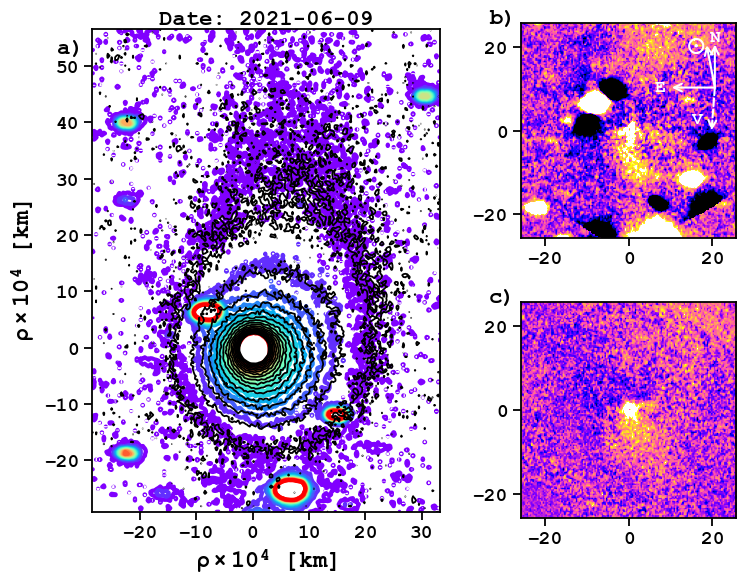}
  \caption{Isophotes of the observed (colored) and modeled (black) images of comet C/2017 K2 (PANSTARRS) obtained on June 09, 2021 at heliocentric distance of 6.2~au are depicted in panel~a. Panel~b and panel~c show the observed and simulated coma morphology processed with the digital Larson--Sekanina filter, consequently.}
     \label{fig2021-06-09}
\end{figure}

The images obtained on March 20, 2021 (Fig.~\ref{fig2021-03-20}) and June 9,~2021 (Fig.~\ref{fig2021-06-09}) were successfully modeled as ejection from a cone with a large half-opening angle located on the illuminated hemisphere of the comet nucleus.
\cite{2020ATelManzini} reported the detection of jet-like features in the coma at heliocentric distance as large as about 8~au. The digitally processed images, which had been acquired on June 9, 2021 at approximately 6~au, revealed a faint jet-like structure  oriented in the same direction as the ejection cone from the sunlit hemisphere (see Fig.~\ref{fig2021-06-09}b). Particles ejected into  possible jets likely occupy the inner part of the coma, meanwhile, its outer part are populated by dust expelled at earlier times and at distances $r_{h} > 8$~au. Consequently, we conclude that prior to June 9, 2021, the coma was dominated by the emission regime~1. The oldest particles, which have governed the comae visible in  Fig.~\ref{fig2021-03-20}) and Fig.~\ref{fig2021-06-09} a), were ejected $\sim$ 5 years before the observations. The half-opening angle of the ejection cone increased linearly throughout the activity and reached 50 degrees at the time of observations. In both cases, there is a slight deviation of the ejection cone from the normal to the surface of order of 3–5 degrees.
The minimum particle size is fixed at $a_{min} = 10~\mu$m for both cases; however, it is worth noting that this is not the lower limit. The simulation with the minimum particle size smaller than 10 $\mu$m reproduces the observed coma morphology successfully, but the small particles possess higher velocities and occupy the outer coma regions where it becomes indistinguishable from the background noise. The maximum particle size lies within a range of $200 - 250$~$\mu$m for both observation epochs. For the June 9, 2021 data set, the simulation yields multiple acceptable solutions by varying the power-law index $n$ and $a_{\max}$ parameters. For example, acceptable fits are obtained using both  $n = 2.5$, $a_{max} = 200$~$\mu$m, and $n = 2.0$, $a_{\max} = 160$~$\mu$m. Because intermediate values yield poorer agreement with the observations, we do not treat these two cases as upper and lower bounds constraining the model parameters. \cite{2018Hui} and \cite{2019Jewitt} simulated the coma morphology of K2  using observations obtained across a heliocentric range of 15.9 -- 13.9~au. Applying the Monte Carlo model with a fixed index of -3.5 for differential power-law size distribution, they varied the particle size parameters and the onset time of activity. The near-circular coma appearance was successfully reproduced by submilimeter-to-milimeter-sized particles with radii between 0.5 and 2 mm. 

To reproduce the images acquired at 6.8 - 6.2~au the smaller particles are required by the model, which is aligned with the development of a tail that is probably populated by particles more sensitive to solar radiation pressure. 

\subsubsection{\textit{The 2021 October 15 observation epoch}}
\begin{figure}[ht!]
\centering
\includegraphics[width=\hsize]{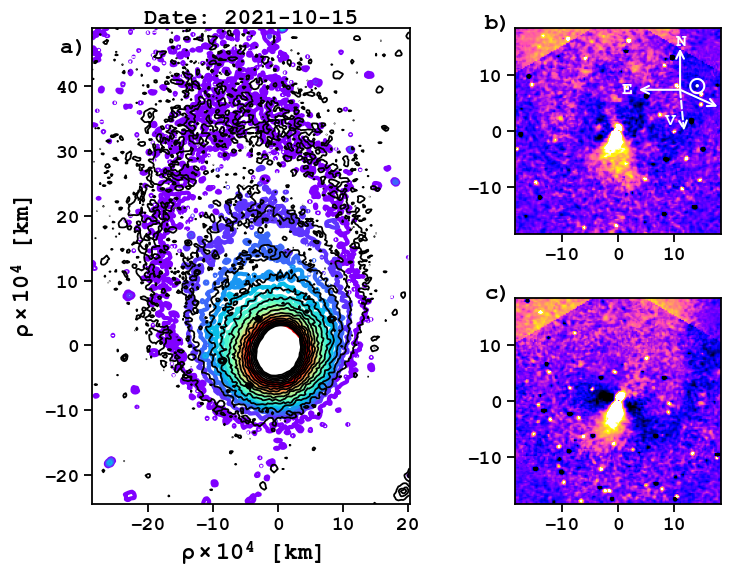}
  \caption{Same as in Fig.~\ref{fig2021-06-09} for the October 15, 2021 data set gathered at heliocentric distance of 5.1~au.}
     \label{fig2021-10-15}
\end{figure}

The subsequent data set obtained on October 15, 2021, could not be described solely by emission from the illuminated surface. The prominent hidden jet-like feature was isolated from the coma with the digital Larson-Sekanina filter (see Fig.~\ref{fig2021-10-15}). To reproduce the coma morphology the model incorporated regime~1 with parameters close to the best-fit values determined from the previous two epochs and regime~2 describing the emission from an active source. The active area was located at the latitude $\varphi \approx 83^\circ$, close to the illuminated pole of the nucleus with a spin axis orientation of $\alpha = 121.5^\circ, I = 10.0^\circ$.  We adopted the rotation period of 166.5~h, reported by \cite{Kleshchonok2025}, as it was derived from the modeling of coma morphological features over a heliocentric distance range relevant to our observations. However, when the active region is located close to the pole, variations in the rotation period do not significantly affect the simulation results. The onset of local activity was fixed based on the following considerations. Since the purely sunlit emission model (regime~1) describes the two preceding epochs adequately, it implies that the ejection from the illuminated surface was likely dominated at those heliocentric distances. During the time span between the previous epoch and the current one, the dust released from the localized source could only form the inner coma confined within the jet-like feature in Fig.~\ref{fig2021-10-15} b). Consequently, we constrain the onset of the local source activity at the previous epoch, approximately 129~days prior to the observations. As a result, dust emitted from the localized source accounts for $\approx 9\%$ of the cumulative dust released since the beginning of activity up to the time of observation.
The particle size parameters did not changed, while the power-law index increased indicating an increase in the proportion of smaller particles.

\subsubsection{\textit{The 2022 June 20, July 3, and July 18 observation epochs}}
The subsequent three epochs were separated by relatively short time intervals: 14 days between the observations obtained on June 20 and July 3, 2022, and 16 days between the July 3 and July 18, 2022 datasets. Nevertheless, the viewing geometry changed substantially over this period, resulting in distinctly different projected coma morphologies in the three images. Consequently, obtaining a consistent interpretation of all three epochs and constraining a self-consistent set of model parameters was a non-trivial task.

\begin{figure*}[t]
    \centering
    \includegraphics[width=14.cm]{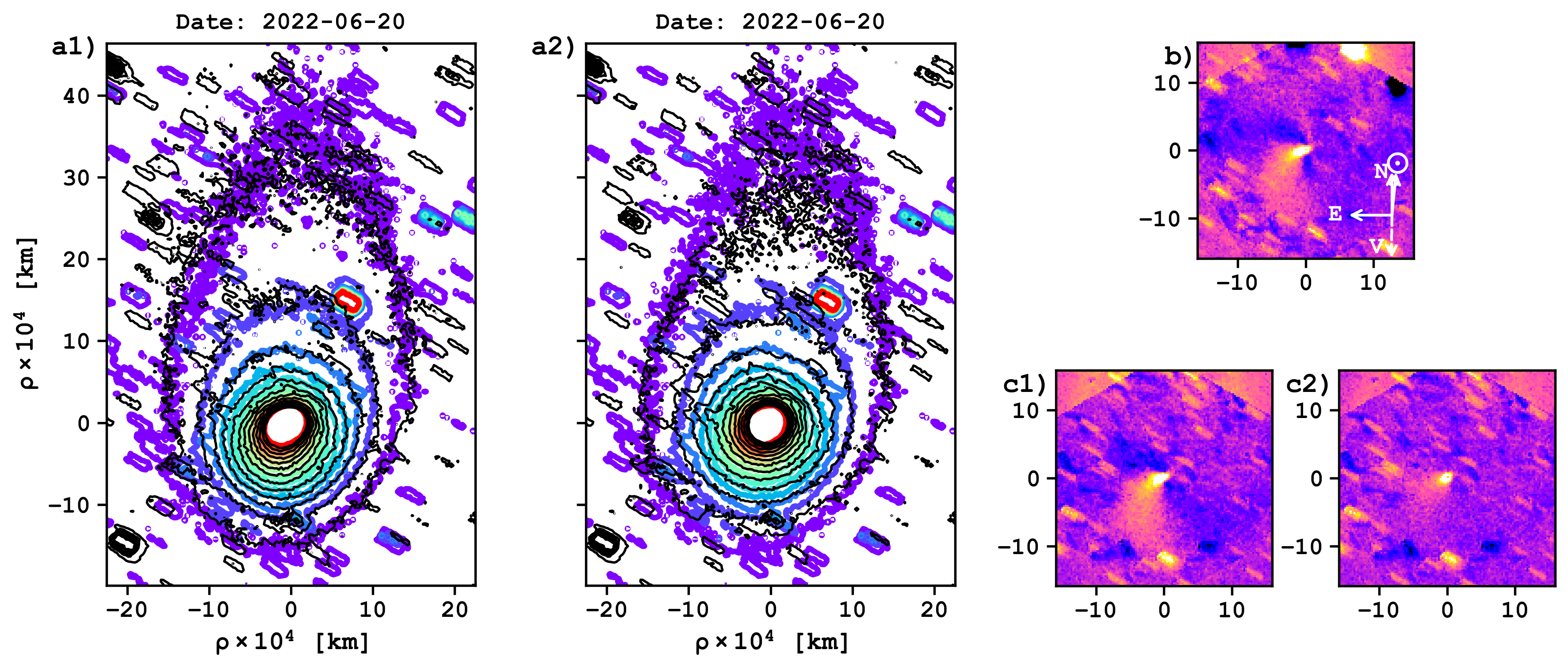}
    \caption{Isophotes of the observed (colored) and modeled (black) images of comet C/2017 K2 (PANSTARRS) obtained on June~20,~2022, at a heliocentric distance of 2.8~au. The left panel shows the model fit obtained by combining regimes~1 and~2, while the middle panel shows the model fit obtained by combining regimes~1 and~3. The right panel shows the observed and simulated coma morphologies after processing with the digital Larson--Sekanina filter.}
    \label{fig2022-06-20}
\end{figure*}

\begin{figure}[hb!]
\centering
\includegraphics[width=\hsize]{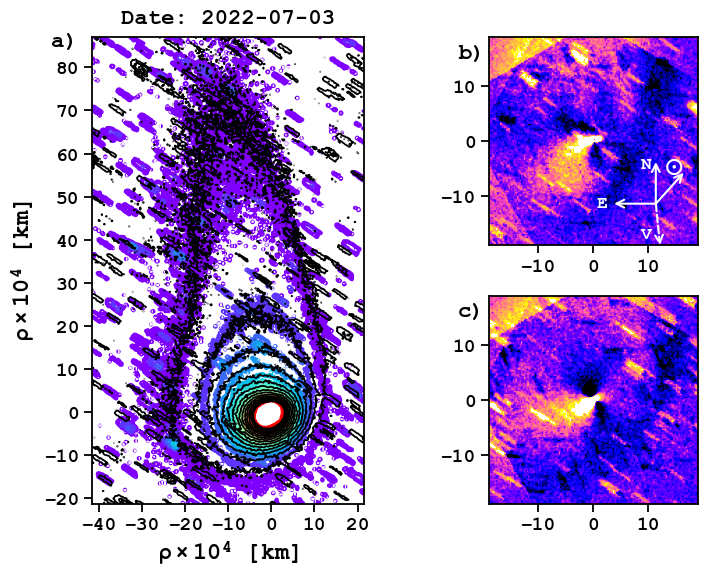}
  \caption{Same as Fig.~\ref{fig2021-06-09} for the July 3, 2022 data set obtained at 2.7~au.}
     \label{fig2022-07-03}
\end{figure}

\begin{figure}[b!]
\centering
\includegraphics[width=\hsize]{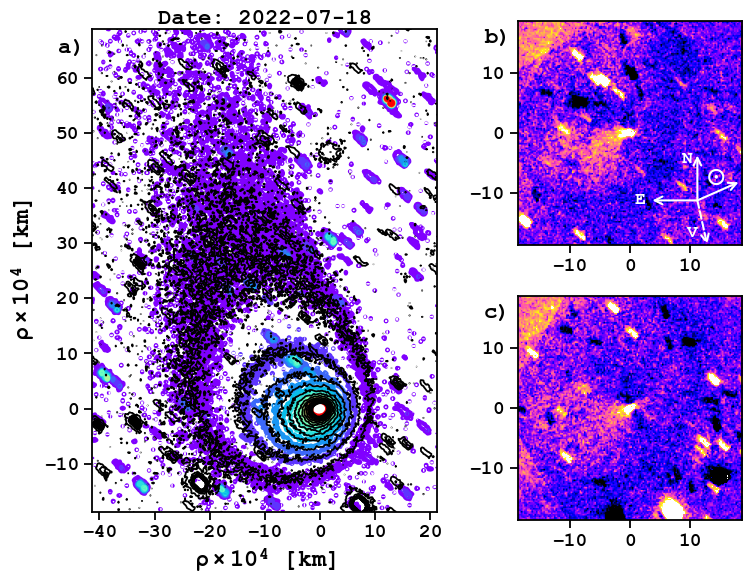}
  \caption{Same as Fig.~\ref{fig2021-06-09} for the July 18, 2022 data set obtained at 2.6~au.}
     \label{fig2022-07-18}
\end{figure}

Two distinct models were run: a combination of regimes~1 and 2, and a combination of regimes~1 and 3. The first approach naturally follows from the simulation of the previous epoch. It allows for the interpretation of the clockwise-curved jet, enhanced with the Larson--Sekanina filter (see Figs.~\ref{fig2022-06-20} b), \ref{fig2022-07-03} b), and \ref{fig2022-07-18} b), as emission from a localized active source on a rotating nucleus. For the images obtained on June 20, 2022 this regime provides a close match to both the observed isophotes and the morphology of the inner coma region. The results of the simulation are depicted in Figs.~\ref{fig2022-06-20} a1), c1). However, this approach requires a substantial adjustment of the active region coordinates ($\varphi, \lambda$) and yields an extremely long rotation period of $P \sim 2000~\mathrm{h}$. Previous studies have reported inconsistent estimates of the nucleus rotation period. \cite{2022ATelManzini} reported a rotation period of $155\pm10$ days ($3700~\mathrm{h}$) based on the evolution of coma morphology observed over 39 months, at heliocentric distances of 16.1--14.3 au. \cite{2024IcarGarsia} derived a much shorter period of 14.24 h from the periodogram analysis of photometric observations conducted between 2.6 and 2.3 au. More recently, \cite{Kleshchonok2025} found out a rotation period of $166.50\pm0.02$ h based on a geometrical model of the coma morphology observed between 6.8 and 5.4 au. 
The period of $P \sim 2000~\mathrm{h}$ adopted to successfully reproduce the coma morphology observed on June 20, 2022 is closer to the value derived by \cite{2022ATelManzini}. However, such a long rotation period would imply an unstable rotational state of the nucleus.  Moreover, our simulations of the remaining two epochs could not be reproduced without varying $\alpha$, $I$, and $P$ for the $\varphi$ and $\lambda$ fixed. Incorporating spin-axis precession and a time-dependent period $P(t)$ would introduce a large number of sensitive free parameters, significantly increasing solution degeneracy. Consequently, the geometric parameters obtained for the June 20, 2022 data set and listed in Table~\ref{tab:combined_models} should be considered as instantaneous snapshot. At this epoch, the angle between the observer and the comet's orbital plane was merely $\approx 0.4^\circ$, placing the Earth essentially within the orbital plane. This nearly edge-on viewing geometry substantially mitigates out-of-plane projection distortions, providing a clean view of the jet structure and thereby making the derived solution a more reliable approximation of the true physical geometry.

The alternative approach was motivated by the fact that the jet remained consistently directed radially away from the Sun during all three 2022 epochs. It can suggest emission geometry associated with the unilluminated hemisphere. By combining regimes~1 and 3, we avoided the need to invoke spin-axis precession and reproduced the observed isophotes across all three epochs with a single, self-consistent set of parameters, although the orientation of the nucleus spin axis remained unconstrained. The primary advantage of the first approach mentioned above is that it provides a physically plausible illuminated active area and achieves a match to the observed morphology. In contrast, the second approach allows reproducing the observed isophotes at all three observation epochs using a unified set of parameters, without requiring changes in the spin-axis orientation or rotation period. 

Specifically, the emission from the illuminated hemisphere (regime~1) produces particles in the size range  $a_{\min,1} = 30~\mu\mathrm{m}$ and $a_{\max,1} = 100~\mu\mathrm{m}$ for all three observation dates. The power-law index of the particle size distribution remains constant at $3.0$, while the terminal velocity parameter, $B_1$, takes values of $ 0.0045$, and $0.0038$, corresponding to higher particle terminal velocities than that in the preceding observation epoch of 2021. Incorporating an addition source of dust on the illuminated hemisphere (regime~2), which releases short-lived, fast-moving particles ($T_{start,2}$=2022-03-01, $B_2$=0.0008), broadens the required particle-size range  to $a_{\min,1} = 15~\mu\mathrm{m}$ and $a_{\max,1} = 230~\mu\mathrm{m}$ and results in a slightly shallower size distribution with $n = 2.8$. The cone half-opening angle of the sunward emission source, $\epsilon_1$, increases linearly from $20^\circ$ to $60^\circ$ from the start moment of activity to the observation date. The fraction of dust released from the additional active area is approximately $5\%$. 

The alternative scenario, which includes an active source located on the unilluminated side of the nucleus, provides a consistent set of parameters for all 2022 epochs. The lower sizes of particles ejected from the illuminated and unilluminated hemispheres are 30 and 25~$\mu\mathrm{m}$, respectively, while the upper sizes reach 100~$\mu\mathrm{m}$. The power-law index of the particle-size distribution is $n = 3.0$. However, particles ejected from the unilluminated part of the nucleus are characterized by $B_3 = 0.0030$, corresponding to higher ejection velocities than those from the illuminated surface (regime~1). The half-opening angle of the emission cone on the unilluminated hemisphere is relatively wide ($\epsilon_3 = 60^\circ$--$75^\circ$), which is essential to reproduce correctly the flux distribution over the lower, southern, part of the coma images (in Figs.~\ref{fig2022-06-20}~b), Figs.~\ref{fig2022-07-03}~a) and \ref{fig2022-07-18}~a). Nevertheless, a slight systematic discrepancy remains in all images between the observed and the fitted outer isophote towards the projected velocity vector of the comet.
We note that for the July 3 and July 18, 2022 data sets an alternative solutions involving smaller grains ($a_{\min} = 1~\mu$m, $n = 2.0$) were also identified. However, the solution with $a_{\min}$ = 25 -- 30~$\mu$m ($n = 3.0$) shown in Figs.~\ref{fig2022-07-03} and \ref{fig2022-07-18} was preferred because particles in this size range dominate the tail morphology and provide a better fit to the isophotes. The fraction of particles ejected from the unilluminated hemisphere is about $15\%$.

\subsubsection{\textit{The 2024 March 12 observation epoch}}
\begin{figure}[h!]
\centering
\includegraphics[width=\hsize]{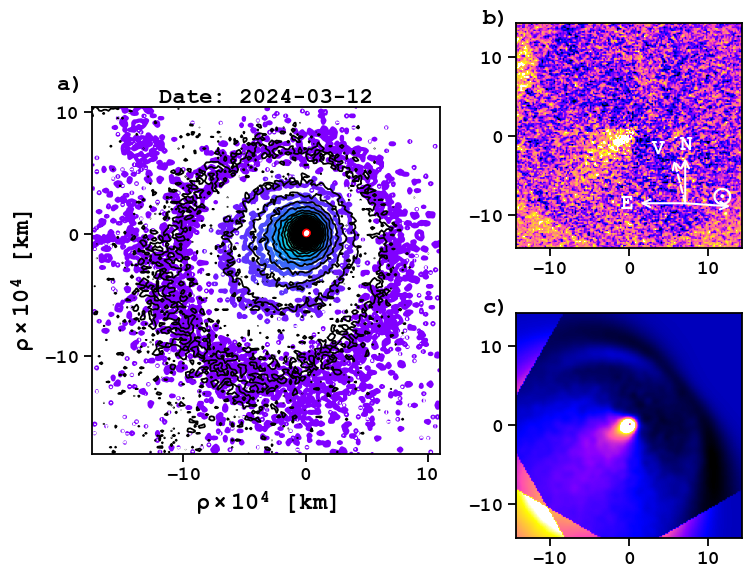}
  \caption{Isophotes of the observed (colored) and modeled (black) images of comet C/2017 K2 (PanSTARRS) obtained on December 3, 2024 at post-perihelion heliocentric distance of 6.2~au are depicted in left panel. The right panel shows the observed and simulated coma morphologies after processing with the digital Larson--Sekanina filter; in the model image (c), the background was omitted to highlight structural details.}
     \label{fig2024-03-12}
\end{figure}

Modeling the coma images taken on March 12, 2024 is particularly important, as it provides the insights into the physical changes that the comet underwent after its perihelion passage. Fig.~\ref{fig2024-03-12} shows the coma image simulated with the model combining ejection regimes 1 and 3.
The minimum size of particles is decreased compared to the results obtained from the simulations of the 2022 epochs. The size distribution index is fixed at $n = 2.0$ and no alternative solutions with a different $n$ value were found, in contrast to the two preceding epochs. At the same time, the initial ejection velocity predictably decreased compared to the pre-perihelion epochs ($B_1 = 0.0060$ and $B_3 = 0.0045$).  From an initial value  of $\epsilon \approx 90^\circ$ in early September 2023, the cone half-opening angle decreased to approximately $70^\circ$ by the epoch of observation. The important conclusion from the modeling of this epoch is that fraction of dust released from the unilluminated hemisphere was equal to that released from the sunlit side of the nucleus. It is thought that the jet was the primary contributor to the cometary tail during this period. Furthermore, the visible coma was formed by dust grains ejected after September 2023. As can be seen from Fig.~\ref{fig2024-03-12} the model isophotes coincide pretty accurately with the observed ones.

\begin{figure}[h!]
    \centering
    \includegraphics[width=\hsize]{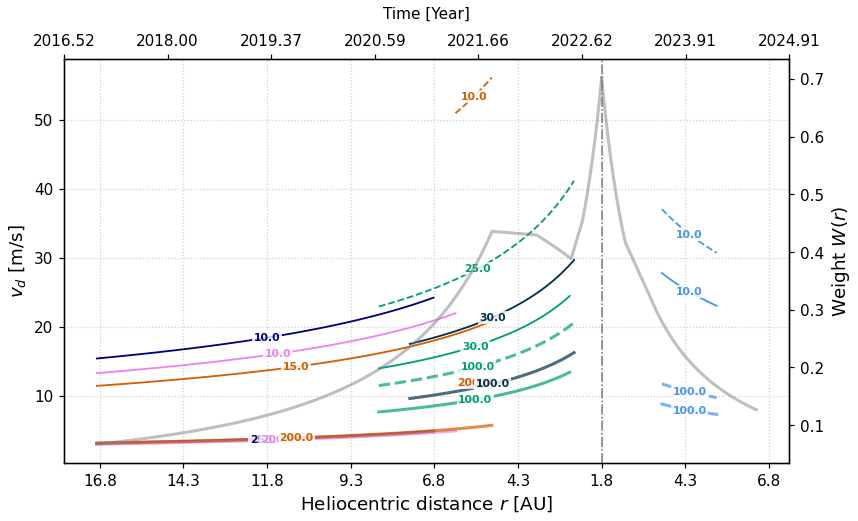}
    \caption{Terminal ejection velocities of dust grains versus heliocentric distance. Solid and dashed lines represent emission in regime 1 and regimes 2 or 3, respectively. The colors mark different observation epochs, spanning from the initial model epoch to the moment of observation. The gray solid line depicts the time-dependent particle weighting factor corresponding to variations in the cometary dust activity (see Eq.{\ref{eq:wi}.})}
    \label{figVelocity}%
\end{figure}

The extracted values of the $B$ parameter listed in Table \ref{tab:combined_models} were used to calculate the initial terminal velocities of dust grains  with Eq.\ref{eq:5} across all epochs. The general trend in the velocities, depicted in Fig.~\ref{figVelocity}, shows that for particles of the different sizes emitted from the illuminated hemisphere (regime~1) no pronounced discontinuities between epochs. At large heliocentric distances the particle velocities range between 2-3~$\mathrm{m\,s^{-1}}$ to 16~$\mathrm{m\,s^{-1}}$ for the minimum and maximum particle sizes. The velocities of particles released from the localized active region on the illuminated hemisphere (regime~2) are systematically higher. For the October 15, 2021 observations, the localize source emits grains within a velocity range of 50 -- 60~$\mathrm{m\,s^{-1}}$. The mean velocity for the 2020 June 06 epoch  was 163~$\mathrm{m\,s^{-1}}$ and 73~$\mathrm{m\,s^{-1}}$ for the smallest (20~$\mu$m) and largest (100~$\mu$m) grains, respectively. The highest velocity values are not shown in Fig.~\ref{figVelocity} as they exceed the scale chosen to ensure visual readability. 

\vspace{12pt}

\section{Brief summary}
We characterize the dust environment of the dynamically new Oort-Cloud comet C/2017~K2 (PANSTARRS) based on photometric observations conducted at heliocentric distances of 15.3~--~2.61~au pre-perihelion and 5.3 -- 8.5~au post-perihelion. Images obtained at seven observation epochs, covering the heliocentric distance interval from 6.8~au pre-perihelion to 6.2~au post-perihelion, were used to simulate the coma and tail of the comet with a Monte Carlo dust-dynamics code built on the formalism of \citet{2003Korsun,Korsun:2010}. By fitting both the observed isophotes and the coma morphology enhanced with the Larson--Sekanina digital filter, we constrained some of key physical properties of dust, including grain sizes, velocities and ejection geometry. The main results are as follows.

\begin{itemize}
  \renewcommand{\labelitemi}{--}   
    \item At heliocentric distances larger than 6~au, the coma is successfully reproduced by a single broad emission cone from the illuminated hemisphere, with the cone half-opening angle increasing from $20^\circ$ to $50^\circ$ over an activity timescale of about 5~yr. No localized source is required at these epochs. By mid-October 2021 (\(r\gtrsim5\)~au), the coma could no longer be described solely by the hemispheric emission. Reproducing the faint, jet-like features revealed by the Larson–Sekanina filter requires an incorporation of a localized source of dust on the illuminated hemisphere of the nucleus. The active area with a latitude of $\varphi\approx83^\circ$ close to the illuminated pole accounts for $\approx$9\% of the total dust ejected into the coma.

    \item An alternative scenario was used to model images from three closely spaced epochs in 2022 (\(2.6<r<2.8\)~au) that incorporates an active area on the non-illuminated nucleus hemisphere. The model allows reproducing the coma morphology across all three epochs with a single, unified parameter set. This model also describes the post-perihelion coma, in which the dust fraction emitted from the active area increases from approximately 15\% to 50\%.

    \item The coma is populated by particles with sizes ranging from 10 to 250~\(\mu \)m at heliocentric distances less than 3~au, the particle size distribution is shallow with an index between 2.0 and 2.5. Closer to perihelion (\(2.6<r<2.8\)~au), the range of grain sizes narrows, while the power-law index increases, indicating a higher proportion of smaller particles. After perihelion passage, at a distance of approximately 5~au, the power-law index returns to 2. The terminal ejection velocities of the particles are low, ranging from a few to several tens of \(\mathrm{m}\,\mathrm{s}^{\mathrm{-1}}\) at large heliocentric distances. However, grains emitted from the active areas on both the illuminated and non-illuminated hemispheres have systematically higher ejection velocities, reaching \(50\)--\(160~\mathrm{m\,s^{-1}}\) depending on grain sizes and heliocentric distance.

     \item The calculated $Af\rho$ values are in good agreement with previously published results, indicating a gradual increase in the comet's activity over the heliocentric distance range of 16 -- 10 au. However, the change in the $Af\rho$ profile near 8 -- 9 au may indicate an enhancement of the activity level, consistent with the detection of jets at approximately 8 au, likely driven by the onset of localized active areas on the nucleus \citep{2020ATelManzini}.

    \item The normalized reflectivity gradient, $S'$, indicates that the reddening of the reflected sunlight increases steeply toward shorter wavelengths, whereas in the red spectral region, the spectral slope approaches zero. The $S'$ for the given spectral interval, calculated as the mean from the observations obtained at various heliocentric distances, varies within an observational uncertainty ($\approx$4~\%). This indicates that the scatter in the reddening is attributed to measurement errors rather than to the short-term variations in the properties of the cometary dust.
    
\end{itemize}

\section*{Acknowledgments}
Access to SkyMapper observing time was supported by the Ukraine - Australia Research Fund of the Australian Academy of Science, in partnership with the Breakthrough Prize Foundation. The research of MH was supported by the Slovak Research and Development Agency under Contracts No. APVV-24-0076 and the grant of Slovak Academy of Sciences (grant Vega No. 2/0067/26).


\bibliographystyle{aa} 
\bibliography{referencesK2} 

\onecolumn

\begin{appendix}
\section{Photometry}
\label{appendix:tables}

\begin{table*} [ht]
\small
\centering
\caption{List of the observations and observing circumstances (in chronological order).
r: heliocentric distance; $\Delta$: geocentric distance; $\alpha$: phase angle}
\label{tab:ObsData}
{
\begin{center}
\begin{tabular}[t]{cccccccccc}
\hline
UT Date&$r_{h}$&$\Delta$&$\alpha$& True &Exp. time&airmass& seeing& seeing& Telescope/\\
  middle of& (au)&(au)& (\textsuperscript{$\circ$}) & anomaly & $N\times$ exp(s) & &  (arcsec)& projected on sky & MPC code\\
exposures & & & & (\textsuperscript{$\circ$})&&&&(km)\\
\hline
2017/09/29.8781 &15.330&15.420&3.72&220.2& 27$\times$ 60(R)&1.617 & 3.3& 36906& AZT-8/585\\
2017/11/15.7845 & 15.055& 15.204&4.29 &220.6& 20$\times$60(R)&1.841&3.4&37492& AZT-8/585\\
2018/10/05.8149 & 13.091& 13.211&4.32&223.6 & 20$\times$60(R)&1.441&3.3&31619&AZT-8/585\\
2018/10/13.8157 & 13.041& 13.181&4.32&223.7& 20$\times$60(R)&1.569& 3.4&32503&AZT-8/585\\
2019/02/05.1047 & 12.317& 12.454&4.52&225.0& 6$\times$180(B),6$\times$120(V)& 1.296&2.1&18968&RC/B18 \\ 
                &       &       &    &     & 6$\times$120(R),6$\times$120(I)&&&&\\
2019/02/06.0611 & 12.311& 12.445&4.52&225.1& 5$\times$180(B),5$\times$120(V)& 1.492& 1.9&17149& RC/B18\\ 
                &       &       &    &     & 6$\times$120(R),5$\times$120(I)&&&\\
2019/05/18.9580 & 11.650& 11.484&4.94&226.4& 28$\times$60(R)&1.016 & 3.3& 27447& AZT-8/585 \\ 
2019/06/09.9584 & 11.506& 11.321&5.01&226.7& 10$\times$300(B),5$\times$240(V)& 1.059& 2.7&22169& RC/B18  \\ 
                &       &       &    &     & 5$\times$180(R),3$\times$180(I)&&&\\
2019/06/25.9103 & 11.401& 11.221&5.07&226.9& 6$\times$200(B),6$\times$200(V)& 1.014& 2.0&16276&NC/056\\ 
                &       &       &    &     & 6$\times$200(R) &&&\\
2019/06/30.9112 & 11.368& 11.193&5.09&227.0& 15$\times$60(R)&1.020& 2.8&22730&AZT-8/585\\
2019/08/19.8083 & 11.035& 10.989&5.26&227.7& 4$\times$200(B),7$\times$200(V)& 1.023& 2.6&20722&NC/056\\ 
                &       &       &    &     & 5$\times$200(R) &&&\\
2019/09/22.7634 & 10.801& 10.898&5.28&228.2& 7$\times$200(V),5$\times$200(R)& 1.102& 2.6&20550& NC/056\\ 
2019/10/01.6832 & 10.746& 10.875&5.26&228.4& 6$\times$180(B),5$\times$180(V)& 1.138& 2.0& 15775&RC/B18  \\ 
                &       &       &    &     & 3$\times$180(R)&&&\\
2019/12/18.6891 & 10.213& 10.525&5.16&229.7& 4$\times$130(B),4$\times$130(V)& 1.761& 2.4&18320&NC/056\\ 
                &       &       &    &     & 4$\times$130(R) &&&\\
2020/11/18.6982 & 7.772& 8.183&4.57&237.5& 12$\times$120(B),10$\times$120(V)& 1.527& 2.3&12965&NC/056\\ 
                &       &       &    &     & 8$\times$120(R) &&&\\
2021/03/20.1550 & 6.822& 6.847&8.35&241.8& 495 (clear)& 1.139& 3.6 &17877&T400/A77\tablefootmark{a}\\
2021/06/09.0449 & 6.165& 5.701&8.73&245.4& 900(clear)& 1.009& 4.0 & 16539&T400/A77\tablefootmark{a}\\
2021/10/11.6755 & 5.111& 5.444&10.23&252.8& 5$\times$240(B),5$\times$240(V)& 1.411& 2.3&9081& RC/B18  \\ 
                &       &       &    &     & 5$\times$180(R), 5$\times$180(I)&&&\\
2021/10/15.6826 & 5.076& 5.447&10.10&253.1& 6$\times$240(B),6$\times$240(V)& 1.547& 2.3&9086& RC/B18 \\ 
                &       &       &    &     & 6$\times$180(R), 5$\times$180(I)&&&\\
2022/06/20.9542 & 2.856& 1.922&9.84& 285.0& $Lum$ & 1.454 & 3.8 &5297 & T200/C23\tablefootmark{a}\\ 
2022/07/03.9308 & 2.742& 1.830& 11.46& 288.1& $Lum$ & 1.564 & 3.8 & 5043&T200/C23\tablefootmark{a}\\ 
2022/07/18.9108 &2.615 & 1.812& 16.48 & 292.0 & $Lum$ & 1.812 & 3.8 &4993 & T200/C23\tablefootmark{a}\\  
2024/03/12.4361& 5.238& 5.239&10.89&108.2& 7$\times$180(u),7$\times$180(v)& 1.695& 1.9& 7219& SkyMapper/Q55  \\ 
                &       &       &    &     & 7$\times$60(g), 7$\times$60(r)\\
             &       &       &    &     & 7$\times$60(i), 7$\times$60(z)&&&\\
2024/03/19.4313& 5.298& 5.414&10.59&108.7& 6$\times$120(u),6$\times$120(v)& 1.881& 2.1& 8245& SkyMapper/Q55 \\ 
                &       &       &    &     & 6$\times$60(g), 6$\times$60(r)\\
                        &       &       &    &     & 6$\times$60(i),6$\times$60(z)&&&\\
2025/02/23.7883 & 8.044& 7.709&6.78&123.6& 30$\times$60(B),27$\times$40(V)& 1.213& 2.2&12300&AZT-8/585\\ 
                &       &       &    &     & 30$\times$30(R) &&&\\
2025/05/01.7424 & 8.544& 9.259&6.78&125.4& 13$\times$60(B),10$\times$60(V)& 1.887& 3.0& 20145&AZT-8/585\\ 
                &       &       &    &     & 10$\times$60(R) &&&\\

\hline
\end{tabular}
\tablefoot{
\tablefoottext{a}{Data was used for coma modeling only}
}
\end{center}
}
\end{table*}

 \begin{table*}[ht]
\centering
\caption{The BVRI magnitudes and $A(0)^{\circ}f\rho $ for comet C/2017K2 (PANSTARRS)}
\label{PhotData1}
{
\begin{tabular}[t]{ccccccccc}
\hline
Date          & $r_{h}$    &  $\Theta$ & B  & V & R & I & R-$A(0)^{\circ}f\rho$  \\
              & au     &   km         & mag& mag & mag&  mag & cm  \\
\hline
2017/09/29& 15.330&116\,500 & --            & --           & 18.24$\pm$0.10&  --           & 3\,040$\pm$770  \\
2017/11/15& 15.055&115\,000 & --            & --           & 18.07$\pm$0.14&  --           & 3\,320$\pm$1\,100 \\
2018/10/05& 13.091& 99\,800 & --            &--            & 17.55$\pm$0.06& --            & 3\,570$\pm$620   \\
2018/10/13& 13.041&99\,600 & --            &--            & 17.43$\pm$0.08& --            & 3\,940$\pm$740   \\
2019/02/05& 12.317&66\,300 & 18.62$\pm$0.03&17.87$\pm$0.04& 17.42$\pm$0.02& 17.09$\pm$0.03& 4\,700$\pm$280  \\
2019/02/06& 12.311& 67\,000 & 18.50$\pm$0.03&17.77$\pm$0.03& 17.42$\pm$0.03& 16.94$\pm$0.03& 4\,700$\pm$350  \\
2019/05/18& 11.637& 87\,000 & --            &--            & 17.04$\pm$0.07& --            & 3\,900$\pm$650  \\
2019/06/09& 12.506& 71\,000 & 17.90$\pm$0.02&17.14$\pm$0.02& 16.74$\pm$0.02& 16.35$\pm$0.02& 6\,000$\pm$350  \\
2019/06/25& 11.401& 65\,000 & 18.11$\pm$0.04&17.27$\pm$0.03 & 16.85$\pm$0.03& --            & 5\,700$\pm$420  \\
2019/06/30& 11.368& 85\,000 & --            &--            & 16.71$\pm$0.08& --            & 5\,000$\pm$1\,000  \\
2019/08/19& 11.035& 55\,000 & 18.10$\pm$0.04&17.24$\pm$0.03 & 16.87$\pm$0.02& --            & 6\,000$\pm$410  \\
2019/09/22& 10.801& 63\,100 & --            &17.05$\pm$0.02& 16.66$\pm$0.02& --            & 6\,000$\pm$370  \\
2019/10/01& 10.746& 68\,300 & 17.68$\pm$0.02&16.97$\pm$0.02& 16.49$\pm$0.02& --            & 5\,800$\pm$360  \\
2019/12/18& 10.213&52\,000 & 17.97$\pm$0.06&17.14$\pm$0.03& 16.72$\pm$0.03& --            & 5\,700$\pm$480  \\
2020/11/18&  7.772&41\,000 & 16.69$\pm$0.02&15.89$\pm$0.04& 15.43$\pm$0.03& --            &8\,300 $\pm$ 680  \\
2021/10/11&  5.111&39\,100 & 14.44$\pm$0.02&13.69$\pm$0.02& 13.28$\pm$0.02& --            &12\,000$\pm$3\,790 \\
2021/10/15&5.076&39\,100& 14.45$\pm$0.03&13.68$\pm$0.02&13.30$\pm$0.01& 12.91$\pm$0.01&11\,600$\pm$600  \\
2025/02/23\tablefootmark{1}& 8.044& 45\,000&17.55$\pm$0.07&16.72$\pm$0.04&16.31$\pm$0.03&15.96$\pm$0.03&3\,200$\pm$250\\
2025/05/01\tablefootmark{1}&8.544&50\,000& -- &--& 17.52$\pm$0.06& -- &2\,300 $\pm$340\\

\hline
\end{tabular}
\tablefoot{
\tablefoottext{1}{post-perihelion}
}
}
\end{table*}

\begin{table*}[ht]
\centering
\setlength{\tabcolsep}{3pt} 
\caption{ The post-perihelion uvgriz magnitudes and $ r-A(0)^{\circ}f\rho $ for comet C/2017 K2 (PANSTARRS)}
\label{PhotData2}
{
\begin{tabular}[t]{lcccccccccc}
\hline
Date          & $r_h$     & $\Theta$ & $u$  & $v$ & $g$ & $r$ & $i$ & $z$ & $r-A(0)^{\circ}f\rho$  \\
              & au      & km         & mag&    mag & mag&  mag & mag& mag& cm  \\
\hline
2024/03/12&5.238& 22700  &16.82$\pm$0.08&16.48$\pm$0.04&15.18$\pm$0.01&14.81$\pm$0.01&14.62$\pm$0.01&14.57$\pm$0.01&6100$\pm$320\\
2024/03/19&5.298& 23500  &17.11$\pm$0.08&16.62$\pm$0.04&15.25$\pm$0.01&14.89$\pm$0.01&14.68$\pm$0.01&14.64$\pm$0.01&5970$\pm$300\\
\hline
\end{tabular}
}
\end{table*}

\begin{table*}[ht]
\centering
\caption{The normalized reflectivity gradient, $S^\prime(\lambda_1,\lambda_2)$, in $\%/1000\,\text{\AA}$ for comet C/2017 K2 (PANSTARRS)}
\label{PhotData3}
{
\begin{tabular}[t]{ccccccccc}
\hline
 $r_{h}$,    &   B-V   &  V-R  &  R-I  & $u-v$ & $v-g$ & $ g-r$ & $r-i$ & $i-z$  \\
 au     &         &       &       &       &       &        &       &         \\
\hline
12.317& 15.3$\pm$4.0 &  3.6$\pm$2.3 &-2.2 $\pm$2.3&  --      &  --        &   --      &  --       & --\\
12.311&  9.2$\pm$3.4 & -4.1$\pm$2.2 &   --        & --       &  --        &   --      &  --       & --\\  
11.506& 10.9$\pm$2.6 &  2.7$\pm$1.6 & 2.6 $\pm$2.0&  --      &  --        &   --      &  --       & --\\
11.401& 10.2$\pm$4.1 &  4.6$\pm$3.9 &   --        & --       &  --        &   --      &  --       & --\\ 
11.035& 15.3$\pm$4.3 & -0.3$\pm$3.4 &   --        & --       &  --        &   --      &  --       & --\\ 
10.801&      --      &  0.4$\pm$2.8 &   --        & --       &  --        &   --      &  --       & --\\ 
10.746&  6.3$\pm$2.9 &  4.9$\pm$1.8 &   --        & --       &  --        &   --      &  --       & --\\ 
10.213& 16.6$\pm$5.4 & -0.1$\pm$4.5 &   --        & --       &  --        &   --      &  --       & --\\ 
 7.772& 12.6$\pm$3.5 &  6.9$\pm$4.6 &   --        & --       &  --        &   --      &  --       & -- \\ 
 5.111&  6.5$\pm$2.7 &  1.8$\pm$1.8 &   --        &  --      &  --        &   --      &  --       & -- \\
 5.076& 11.6$\pm$2.9 & -0.9$\pm$1.0 & 2.8$\pm$1.1 &  --      &  --        &   --      &  --       & -- \\
5.238\tablefootmark{1}&        --   &     --      &   --     & 60$\pm$22  &19.0$\pm$3.0&6.0$\pm$1.0&3.9$\pm$0.6&3.0$\pm$1.0 \\ 
5.298\tablefootmark{1}&          --   &     --       &   --        & 37$\pm$23&13.0$\pm$1.0&9.0$\pm$1.0&1.0$\pm$1.0&2.0$\pm$1.0 \\ 
8.544\tablefootmark{1}&  16.7$\pm$6.0 &  2.1$\pm$4.0 & 1.5$\pm$3.0 & --       &  --        &   --      &  --       & --     \\    
\hline 
                       &             &           &           &     &      & &  & \\
$\bar{S}^\prime(\lambda_1,\lambda_2)$ & 11.9$\pm$3.7 & 1.7$\pm$3.1 & 1.1$\pm$2.8 & 48.5& 16.0& 7.5& 2.4 &2.5\\
 $\bar{\sigma}$                      &  3.8         & 2.8         & 1.8         & 22.5& 2.0&  1.0& 0.8& 1.0\\
\end{tabular}
\tablefoot{
\tablefoottext{1}{post-perihelion}
}
}
\end{table*}

\longtab[4]{
\begin{landscape}
\renewcommand{\arraystretch}{1.3} 
\begin{longtable}{lccccccc}
\caption{Summary of comet dust modeling parameters across different epochs}\\
\label{tab:combined_models} \\
\hline\hline
Parameter & \multicolumn{7}{c}{Epochs} \\
\hline
\endfirsthead
\caption{continued.}\\
\hline\hline
\hline
\endhead
\hline
\multicolumn{8}{r}{Continued on next page} \\
\endfoot
\hline
\endlastfoot

           & 2021-03-20 & 2021-06-09 & 2021-10-15 & 2022-06-20 & 2022-07-03 & 2022-07-18 & 2024-03-12 \\
\hline

Start date (1) & \multicolumn{6}{c}{2016-06-01} & 2023-09-01 \\
Start date (2) & -- & -- & 2021-06-09 & 2022-06-02 & -- & -- & --\\
Start date (3) & -- & -- & -- & 2022-03-01 & 2022-03-01 & 2022-03-25 & 2023-09-01\\
\hline
Min radius (1) & 10 $\mu$m & 10 $\mu$m & 15 $\mu$m & 30 $\mu$m / 15 $\mu$m \tablefootmark{(1)} & 30 $\mu$m & 30 $\mu$m & 10 $\mu$m \\
Min radius (2) & -- & --  & 10 $\mu$m & 20 $\mu$m & -- & -- & -- \\
Min radius (3) & -- & --  & -- & 25 $\mu$m & 25 $\mu$m & 25 $\mu$m & 10 $\mu$m \\
Max radius (1) & 250 $\mu$m & 200 $\mu$m & 200 $\mu$m & 100 $\mu$m / 230 $\mu$m  \tablefootmark{(1)}& 100 $\mu$m & 100 $\mu$m & 100 $\mu$m \\
Max radius (2) & -- & -- & 200 $\mu$m & 100 $\mu$m & -- & -- & -- \\
Max radius (3) & -- & -- & -- & 100 $\mu$m & 100 $\mu$m & 100 $\mu$m & 100 $\mu$m \\
\hline

$\epsilon$ (1) & $20^\circ\rightarrow 50^\circ$ & $20^\circ\rightarrow 50^\circ$ & $20^\circ\rightarrow 70^\circ$ & $20^\circ\rightarrow60^\circ/20^\circ\rightarrow70^\circ$ \tablefootmark{(1)} & $20^\circ\rightarrow60^\circ$ & $20^\circ\rightarrow60^\circ$ & $90^\circ\rightarrow70^\circ$ \\
$\epsilon$ (2) & -- & -- & $27^\circ$ & $70^\circ$ & -- & -- & -- \\
$\epsilon$ (3) & -- & -- & -- & $70^\circ$ & $60^\circ$ & $75^\circ$ & $65^\circ$ \\
\hline

Power index & 2.0 & 2.5 & 3.0 & 3.0/2.8 \tablefootmark{(1)} & 3.0 & 3.0 & 2.0 \\
Velocity (1); $A_1=0.0$&  $B_1=0.005$ & $B_1=0.0058$ & $B_1=0.0055$ & $B_1=0.0045$ & $B_1=0.0045$ &  $B_1=0.0038$ &  $B_1=0.0060$ \\
Velocity (2); $A_2=0.0$& -- & -- &  $B_2=0.0025$ &  $B_2=0.0008$ & -- & -- & -- \\
Velocity (3); $A_3=0.0$& -- & -- &  -- &  $B_3=0.0030$ & $B_3=0.0030$ & $B_3=0.0030$ & $B_3=0.0045$ \\
Dust contribution\tablefootmark{(2)}& 0\% & 0\% & 9\% & 14.7\%/ 5.2\%  \tablefootmark{(1)}& 15\% & 14.7\% & 50\% \\
\hline

Deviation (1) \tablefootmark{(3)} & $2.8^\circ$ & $5.4^\circ$ & $5.8^\circ$ & $5.0^\circ$ & $13.0^\circ$ & $10.0^\circ$ & $5.0^\circ$ \\
Deviation (2) \tablefootmark{(3)} & -- & -- & $10^\circ$ & -- & -- & -- & -- \\
Deviation (3) \tablefootmark{(3)} & -- & -- & -- & $16.2^\circ$ & $15.6^\circ$ & $13.9^\circ$ & $6.3^\circ$ \\
$\alpha$, $I$ & -- & -- & $121.5^\circ; 10.0^\circ$ & $100.0^\circ; -25.0^\circ$ & -- & -- & -- \\
$\varphi,\lambda$ & -- & -- & $83^\circ;$~-- & $25^\circ; 250^\circ$ & -- & -- & -- \\
\hline
\end{longtable}

\tablefoot{
 \tablefoottext{(1)}{The left- and right-hand values represent parameters determined from the combination of regimes~(1) and (3) and regimes~(1) and (2), respectively.}
\tablefoottext{(2)}{The fraction of dust emitted from the sources 2 and 3 to dust ejected from the illuminated hemisphere (regeme 1), from the moment of avtivity onset.}
\tablefoottext{(3)}{Here, "deviation" denotes the cone axis deflection angle relative to the reference normal vector. The direction of the normal vector depends on the selected emission regime: the normal vector is directed toward the Sun (regime 1); the normal vector corresponds to the local surface normal at latitude $\varphi$ (regime 2); the normal vector is directed along the Sun--comet heliocentric radius vector, away from the Sun, (regime 3).}

}
\end{landscape}
}

\end{appendix}
\end{document}